\documentclass[11pt]{article}

\usepackage{arxiv}
\usepackage[utf8]{inputenc} 
\usepackage[T1]{fontenc}
\usepackage{amsmath,amsfonts,amssymb,amsthm,bm}
\usepackage{graphicx,color}
\usepackage{setspace}  
\usepackage{fancyhdr}
\usepackage[absolute,overlay]{textpos}
\usepackage{multicol}
\usepackage[authoryear,round]{natbib}
\usepackage{booktabs} 
\usepackage{caption}
\usepackage{subcaption}
\usepackage{url}
\usepackage{hyperref}
\usepackage{float}
\usepackage[ruled,vlined]{algorithm2e}
\usepackage{adjustbox}
\usepackage{bbm}
\usepackage{multirow}
\newcommand{\bolds}[1]{\boldsymbol{#1}}

\newcommand{\calA}{{\cal A}}
\newcommand{\calB}{{\cal B}}

\newcommand{\calH}{{\cal H}}

\newcommand{\calO}{{\cal O}}

\newcommand{\calW}{{\cal W}}

\newcommand{\bbE}{\mathbb{E}}

\newcommand{\bh}{\bolds{h}}

\newcommand{\bbI}{\mathbb{I}}

\newcommand{\bnu}{\bolds{\nu}}

\newcommand{\bbR}{\mathbb{R}}
\newcommand{\bs}{\bolds{s}}

\newcommand{\bu}{\bolds{u}}

\newcommand{\bv}{\bolds{v}}

\newcommand{\bbV}{\mathbb{V}}

\newcommand{\bx}{\bolds{x}}
\newcommand{\bX}{\bolds{X}}

\newcommand{\bzero}{\mathbf{0}}

\newcommand{\bSigma}{\bolds{\Sigma}}

\newcommand{\bmu}{\bolds{\mu}}

\newcommand{\given}{\,|\,}
\newcommand{\lrnd}{\left(}
\newcommand{\rrnd}{\right)}
\newcommand{\lsq}{\left[}
\newcommand{\rsq}{\right]}
\newcommand{\lcur}{\left\lbrace}
\newcommand{\rcur}{\right\rbrace}
\renewcommand{\tilde}{\widetilde}
\renewcommand{\hat}{\widehat}

\newtheorem{prop}{Proposition}[section]
\newtheorem{lemma}{Lemma}[section]

\title{A Local-to-Global Framework for  Non-Parametric Estimation of the Anisotropic Pair-Correlation Function}

\author{
Pierfrancesco Alaimo Di Loro\\
    \scriptsize{Dipartimento GEPLI}\\
    \scriptsize{Libera Università Maria Ss. Assunta (LUMSA)}\\
    \scriptsize{\texttt{p.alaimodiloro@lumsa.it}}\\
\And
    Marco Mingione\\
    \scriptsize{Dipartimento di Scienze Motorie, Umane e della Salute}\\
    \scriptsize{Università di Roma ``Foro Italico''}\\
    \scriptsize{\texttt{marco.mingione@uniroma4.it}}\\
    \And
    Jorge Mateu\\
    \scriptsize{Department of Mathematics}\\
    \scriptsize{Universitat Jaume I}\\
    \scriptsize{\texttt{mateu@uji.es}}\\
}

\begin{document}

\maketitle

\begin{abstract}
We develop a framework for estimating the anisotropic pair correlation function of a spatial point process by aggregating local estimators of intensity-reweighted reduced Palm intensities. By separating local kernel correction from global pooling, the framework allows familiar first-order estimation methods to be combined into alternative anisotropic pcf estimators and compared within a common analytical formulation. Window normalization therefore emerges as a natural choice rather than a prerequisite for good global performance. We characterize local and global bias through kernel moments and an effective global smoothing kernel, derive exact Poisson variance formulas, and recover the customary translation-corrected estimator by internal displacement-dependent weighting. We also investigate calibration to the observed point-pattern size, distinguishing exact Poisson results from empirical weighted ratios and applications beyond the Poisson setting. The reported known-intensity simulations illustrate how kernel correction, aggregation and calibration interact, with calibration and corrected border estimators performing well in the considered scenarios. The framework provides a common basis for designing and comparing anisotropic estimators, while clarifying the assumptions and limitations of their theoretical and empirical properties.
\end{abstract}

\section{Introduction}

The pair correlation function (pcf) is a cornerstone of spatial statistics, capturing the second-order structure of a point process by quantifying departures from the independent Poisson benchmark at given interpoint displacements. In the isotropic setting it is related to the derivative of Ripley's $K$-function \citep{ripley1976second,ripley1977}, and it has become fundamental for analyzing spatial interaction in fields such as ecology \citep{fuentes2025nonparametric}.

Recent times have seen a resurgence in the study of second-order characteristics of spatial and spatio-temporal point processes, with many contributions concerned with the interactions across events in Gibbs and Hawkes processes \citep{Dereudre2019, Flint2022} and improving the estimation of the pair correlation function as a preliminary estimator to capture such patterns in the data \citep{shaw2021globally, baddeley2025improved}.
Despite its importance, non-parametric estimation of the pcf remains challenging, especially on bounded domains. Classical kernel-based estimators rely on specific weighting and edge-correction factors that are applied over pairs of points, each providing a final estimator with desirable analytical properties. As a result, the literature offers a range of estimators that differ in their construction, interpretation, and theoretical underpinnings, with their components often specified jointly, making it hard to assess the roles of smoothing, edge correction and aggregation, separately.

In this paper, we rely on the expression of the pcf as an intensity-reweighted reduced Palm intensity. This allows us to reformulate a second-order estimation problem into a collection of local conditional first-order problems \citep{daley2006introduction, collins2025efficient}. Local pcf summaries are already available, notably as isotropic local indicators of spatial association (LISA) \citep{baddeley2016spatial}, and local summary statistics have recently received renewed attention \citep{d2026local}. Our focus is different: we construct local estimators of the full anisotropic pcf and use them as building blocks for a family of global estimators. The practical value of this modular construction is that it makes familiar first-order smoothing and boundary-correction methods available as building blocks for anisotropic pcf estimation. Local kernel correction and the weighting used to combine local estimates can then be specified separately and assessed jointly through their effect on global estimation error. This provides a systematic way to construct and compare alternative estimators, while retaining the customary translation-corrected estimator as an exactly recovered reference case.

In particular, we derive bias expressions under SOIRS assumptions, exact local and global variance formulas under Poisson assumptions, and introduce the effective global smoothing kernel to describe the interaction between local correction and aggregation. The customary translation-corrected estimator is recovered exactly through internal weighting at the observed displacements. The globally intensity-reweighted approach of \citet{shaw2021globally} is a closely related alternative, based on aggregation of first-order intensity over pairs rather than aggregation of local Palm estimates. Finally, we characterize count calibration under Poisson assumptions and examine its empirical performance beyond this setting. A simulation study compares the resulting constructions under the considered settings.

The remainder of the paper is organized as follows. Section~\ref{sec:pcf} reviews background material on spatial point processes and pair correlation functions. Section~\ref{sec:pcfasrci} introduces our theoretical framework and derives the corresponding estimators.  Section~\ref{sec:simstudy} presents simulation studies illustrating the performance of the proposed estimators, Section~\ref{sec:realdata} presents two illustrative applications, and Section~\ref{sec:discussion} concludes with a discussion of potential extensions.

\section{Point processes and the Pair Correlation Function}
\label{sec:pcf}
To formalize the proposed approach, we first recall basic definitions and notation for spatial point processes and their second-order characteristics. In particular, we establish the link between intensity functions and the pair correlation function, which provides the foundation for the unified framework developed in the next section.

Let $X$ be a locally finite and simple point process defined over the Euclidean space $\bbR^2$, and let \(\Xi:=\sum_{x_i\in X}\delta_{x_i}\) denote the associated random counting
measure. It determines the distribution of the number of points in any bounded set $A\in\calB$:
\begin{equation*}
    N(A):=\int_A\Xi(d\bs)=\sum_{\bx_i\in X}I_A(\bx_i),\quad A\in\calB,
\end{equation*} 
where $I_D(\cdot)$ denotes the indicator function on the set $D$, $\calB$ is the class of bounded Borel sets in $\bbR^2$. For Borel sets \(A_1,A_2\subset \mathbb R^2\), define the second factorial counting measure by:
\begin{equation*}
N^{(2)}(A_1\times A_2):=\int_{A_1}\int_{A_2}\mathbf 1\{\bu_2\neq \bu_1\} 
\,\Xi(d\bu_2)\Xi(d\bu_1)=\sum_{\bx_i\in X}
\sum_{\bx_j\in X\setminus\{\bx_i\}} I_{A_1}(\bx_i)\cdot I_{A_2}(\bx_j).
\end{equation*}
We restrict attention to point processes admitting first- and second-order product densities. 
That is, we assume that there exist locally integrable functions \(\lambda\) and \(\lambda_2\) such that, for all bounded Borel sets
\(A,A_1,A_2\subset\mathbb R^2\):
\begin{equation*}
\begin{aligned}
&\bbE\lsq N(A)\rsq=\int_A \lambda(\bu)\,d\bu,\qquad \mathbb E\lsq N^{(2)}(A_1\times A_2)\rsq=\int_{A_1}\int_{A_2}
\lambda_2(\bu_1,\bu_2)\,d\bu_1\,d\bu_2 .
    \end{aligned}
\end{equation*}
The functions \(\lambda(\cdot)\) and \(\lambda_2(\cdot,\cdot)\) are called the first and second-order intensity functions, respectively.
Heuristically, when the corresponding local limits exist, the intensity functions can be defined as:
\begin{equation}
    \begin{aligned}
        &\lambda(\bs):=\lim_{|d\bs|\rightarrow 0}\frac{\bbE\lsq N\lrnd d\bs\rrnd\rsq}{|d\bs|}, \quad \bs\in\bbR^2\\
        &\lambda_2(\bs_1, \bs_2):=\lim_{|d\bs_1|, |d\bs_2|\rightarrow 0}\frac{\bbE\lsq N^{(2)}\lrnd d\bs_1\times d\bs_2\rrnd\rsq}{|d\bs_1|\cdot |d\bs_2|},\quad \bs_1,\bs_2\in\bbR^2,
    \end{aligned}
\end{equation}
where $d\bs$ denotes an infinitesimal neighborhood around the point $\bs$ and $|\cdot|$ denotes the Lebesgue measure on $\bbR^2$.

Notice that \(\lambda_2(\bs_1,\bs_2)\) is a factorial product density and, as such, it describes the off-diagonal second-order structure of the process. Consequently, it is only interpretable for \(\bs_1\neq \bs_2\), and its value for $\bs_1=\bs_2$ is immaterial. 
The process is said to be $1$-st order stationary if $\lambda(\bs)=\lambda\,\forall\,\bs\in\bbR^2,$  i.e., the intensity function is constant throughout the space. It is $2$-nd order stationary if, in addition, \(\lambda_2(\bs_1,\bs_2)\) depends on \(\bs_1\) and \(\bs_2\) only through
their displacement \(\bs_2-\bs_1\), for \(\bs_1\neq\bs_2\).

First- and second-order stationarity are intrinsically related, with the second-order behavior implicitly influenced by the first-order structure. In particular, when the first-order intensity function is not constant, the probability of jointly observing points at two locations is affected by both the first- and second-order intensities. 
This parallels the challenge of assessing dependence between real-valued random variables when their mean exhibits spatial or temporal trends.
Because of this dependency, the theory of second-order stationarity has traditionally been developed under the simplifying assumption of first-order stationarity \citep{ripley1976second}. However, this assumption is often overly restrictive and may not adequately capture the complexity of real-world point patterns.

\citet{baddeley2000non} and \citet{van2011aj} introduce the concept of \textit{Second Order Intensity-Reweighted Stationary Process} (SOIRS). Assume that \(\lambda(\bs)>0\) on the region under consideration. Rather than in terms of the second-order intensity function of the original measure $\Xi$, stationarity is analyzed in terms of the re-weighted random measure $\tilde{\Xi}=\sum_{i}\frac{\delta_{\bx_i}}{\lambda(\bx_i)}$, such that:
\begin{equation*}
    \bbE\lsq\tilde{N}(A)\rsq=\tilde{\Lambda}(A)=\int_A\frac{1}{\lambda(\bu)}\Lambda(d\bu)=|A|,\quad  A\in\calB.
\end{equation*}
The corresponding second factorial moment measure is given by:
\begin{equation*}
    \bbE\lsq \tilde{N}^{(2)}(A_1\times A_2)\rsq=\int_{A_1}\int_{A_2}\tilde{\Lambda}_2\lrnd d\bu_1\times d\bu_2\rrnd=\int_{A_1}\int_{A_2}\frac{\lambda_2(\bu_1,\bu_2)}{\lambda(\bu_1)\cdot\lambda(\bu_2)}\,d\bu_2d\,\bu_1.
\end{equation*}
The original process is said to be SOIRS if the re-weighted random measure has a translation-invariant second factorial moment measure. This implies that the re-weighted second-order intensity $\frac{\lambda_2(\bs_1,\bs_2)}{\lambda(\bs_1)\cdot\lambda(\bs_2)},\, \bs_2\neq\bs_1\in\bbR^2$ only depends on the displacement between $\bs_1$ and $\bs_2$ and not on their absolute position. Expressing $\bs_2=\bs_1+\bh$ with $\bh\neq\bzero$ without any loss of generality, we can then define a function \(g:\mathbb R^2\to\mathbb R^+\):
\begin{equation}
\label{eq:paircorr}
    g\lrnd\bh\rrnd:=\frac{\lambda_2(\bs_1,\bs_1+\bh)}{\lambda(\bs_1)\cdot\lambda(\bs_1+\bh)}, \quad \bs_1\in\bbR^2,\,\bh\in\bbR^2\setminus\lcur\bzero\rcur,
\end{equation}
which is known as the \textit{pair correlation function} (pcf). Symmetry of the second-order product density implies $g(\bh)=g(-\bh)$, even without isotropy. Its value at $\bh=\bzero$ is not defined by the factorial density ratio; a plotted value there refers to a smoothing estimate or an explicitly assumed continuous extension. Self-pairs are always excluded. 
It captures the second-order dependence structure of the point process, adjusted for spatial variation in first-order intensity. 
The discussion throughout this work focuses on SOIRS processes. Notably, standard (strictly) stationary point processes form a special case of SOIRS processes in which $\lambda(\bs)=\lambda\,\forall\,\bs\in\bbR^2$.

\subsection{Classical estimation approaches}

Obtaining data-driven estimates of $\lambda(\cdot)$ boils down to evaluating (through parametric or non-parametric methods) the expected number of events at each location $\bs\in\bbR^2$. 
If a reliable and accurate estimator $\hat{\lambda}(\cdot)$ of $\lambda(\cdot)$ is available, then the problem of estimating the pair correlation function in Equation \eqref{eq:paircorr} can be tackled. Otherwise, we risk incurring problems similar to \textit{spurious correlations} in the case of real-valued random variables, where common variations in the mean (first-order intensity) are confused with correlations (second order properties) \citep{baddeley2000non}.
Discussion on the estimation of the pair correlation function is covered in various foundational books, such as \cite{stoyan1994fractals, diggle2006spatio, baddeley2016spatial}. In the theoretical derivations below, the first-order intensity $\lambda(\cdot)$ is treated as known and deterministic. Plug-in estimates introduce additional uncertainty that is not covered by these results.

Historically, estimation of the pcf has been approached mostly in the isotropic setting, i.e. the pcf $g(\bh)$ depends only on the distance between points $\|\bh\|$ and we write \(g_0(r):\bbR^+\rightarrow\bbR^+\) for the corresponding radial function.
The estimation of the pcf for SOIRS and isotropic processes (SOIRSI) is typically tackled via the $K$-function $K(\cdot):\bbR^+\rightarrow\bbR^+$, which serves as an intermediary summary statistic defined as the intensity-reweighted expected contribution of further events within a given distance $r$ of a typical event. 
In such a context, the following relationship between the $K$-function and pcf holds:
\begin{equation*}
    K(r)=\int_{\|h\|\le r}g(\bh)\,d\bh=2\pi\int_0^r t \cdot g_0(t)\,dt.
\end{equation*}
Consequently:
\begin{equation*}
    g_0(d)=(2\pi\cdot d)^{-1}\cdot K^{'}(d),\quad d\in\bbR^+
\end{equation*}
where $K^{'}(\cdot)$ denotes the first derivative of the $K$-function.

Let $x=\lcur\bx_1,\dots,\bx_n\rcur$ be a realization of $X$ observed over a bounded window $\calW\subset\bbR^2$.  
\cite{baddeley2000non} argues that a data-driven estimate of the pcf for an SOIRSI point process can be obtained by first estimating the $K$-function and its derivatives, and then rescaling the contributions across circumferences of the corresponding radius. A customary estimator is obtained through standard kernel smoothing methods \citep{scott2015multivariate, silverman2018density} as:
\begin{equation*}
    \hat{g}_0(d)=\frac{(2\pi\cdot d)^{-1}}{|\calW|}\cdot\sum_{\bx_i\in x}\sum_{\bx_j\in x\setminus\lcur\bx_i\rcur}\frac{k_b\lrnd ||\bx_j-\bx_i||;\, d\rrnd}{\lambda(\bx_i)\cdot\lambda(\bx_j)}\cdot w_{ij},
\end{equation*}
where $k_b(\cdot;\, d)$ is a kernel centered in $d>0$ with bandwidth $b$ and $w_{ij}$ is an edge-correction factor  associated to each $(\bx_i, \bx_j)$ that accounts for the bounded observation window $\calW$ (e.g. different versions are discussed in \cite{stoyan1994fractals, baddeley2016spatial}).
In what follows, we will refer to \textit{kernel centered in $a\in \calA$ with bandwidth $b>0$} to a nonnegative deterministic kernel family whose measures converge weakly to a point mass at $a$ as $b\rightarrow 0$, wherever this concentration is compatible with the observation domain, with $\calA$ being any space in which kernel smoothing is sought. This keeps the discussion general enough in the context of bounded domains. 
By construction, the isotropic estimator enforces an isotropic behavior of the second-order structure of the point process under analysis and it is known to present problems when the estimation point $d$ approaches its boundary at $0$ \citep{stoyan1994fractals}.
A less explored but alternative estimation approach allows for anisotropy in the second-order structure of point processes. 
% The isotropic formulation has received more attention in the literature, although anisotropic estimation has a substantial history. 
Its first mentions are due to \cite{Ohser1981} and \cite{Stoyan01011991}, who introduce the idea of evaluating the second-order intensity of a point process for a given distance $d$ and angle $\theta$:
\begin{equation*}
    \lambda_2(r, \theta):\bbR^+\times [0, 2\pi]\rightarrow\bbR^+.
\end{equation*}
The estimation of such a second-order structure through anisotropic $K$-functions and the corresponding derivative is discussed in \cite{stoyan1994fractals}. This expression is at the basis of an interesting line of research about geometric/cylindrical anisotropic $K$-functions, explored in \cite{redenbach2009anisotropy, moller2014geometric, moller2016, RAJALA2016100, SORMANI2020100456}. 
An alternative and more common specification of the anisotropic second-order structure of a first-order stationary process is discussed in \cite{Guan2006,GUAN20071722, shaw2021globally}, where the original Euclidean coordinates are used in place of the \textit{distance}-\textit{angle} pairs:
\begin{equation*}
    \lambda_2(\bs_2-\bs_1)=\lambda_2(\bh)=\lambda^2\cdot g(\bh):\bbR^2\rightarrow\bbR^+,
\end{equation*}
with $\bs_2=\bs_1+\bh$. A customary estimate in such a context is:
\begin{equation}
\label{eq:anispcfclas}
    \hat{g}(\bh)=\frac{1}{|\calW|}\cdot \sum_{\bx_i\in x}\sum_{\bx_j\in x\setminus\lcur\bx_i\rcur}\frac{k_b\lrnd \bx_j-\bx_i;\, \bh\rrnd}{\lambda(\bx_i)\cdot\lambda(\bx_j)}\cdot w_{ij}, \quad \bh\in\bbR^2,
\end{equation}
where $w_{ij}$ is an edge correction factor, whose often expressed as the \textit{translation correction} \citep{baddeley2016spatial}:
\begin{equation}
    \label{eq:transcorr}
    w_{ij}=\frac{|\calW|}{|\calW\cap\lrnd\calW-\bx_{ji}\rrnd|}=\frac{|\calW|}{|\calW_{\bx_{ji}}|}.
\end{equation}
Here $\bx_{ji}:=\bx_j-\bx_i$ and $\calW_{\bv}:=\calW\cap(\calW-\bv)$. Equation \eqref{eq:anispcfclas} is a natural analogue of the isotropic estimator in displacement space. Interestingly enough, such an anisotropic formulation avoids the polar-coordinate singularity appearing in the factor \(1/(2\pi d)\). However, it still requires careful treatment of edge effects when the process is observed only inside a bounded window. 
%Define the observable displacement domain $\calD_{\calW}:=\{\bv:|\calW_{\bv}|>0\}$. 

% For a translation kernel $k_b(\bu;\bs+\bh)=k_b(\bu-\bs;\bh)$, Campbell's formula gives
% \begin{equation}
% \label{eq:customary_expectation}
% \bbE\lsq\hat g_{\mathrm{tr}}(\bh)\rsq
% =\int_{\calD_{\calW}} k_b(\bv;\bh)g(\bv)\,d\bv,
% \end{equation}
% where $\hat g_{\mathrm{tr}}$ denotes Equation \eqref{eq:anispcfclas} with Equation \eqref{eq:transcorr}. If the kernel support lies inside $\calD_{\calW}$, only smoothing bias remains. This provides a reference for our alternative constructions, whose purpose is to offer flexibility in local correction and aggregation rather than to remedy an invalid translation correction.

\section{From local pcf to global estimators}
\label{sec:pcfasrci}
Building on Section~\ref{sec:pcf}, we take advantage of the reduced Palm interpretation of the second-order product density to reformulate pcf estimation as a collection of local first-order intensity estimation problems. The local estimators are then aggregated to estimate the global anisotropic pcf. The resulting global estimator is determined by how each local estimate is smoothed and corrected at the boundary, and by how the local estimates are weighted when pooled. We formulate these choices separately and examine their combined effect on estimation accuracy.
% On a bounded domain, a unit-mass kernel on $\bbR^2$ can lose mass outside the observation window. Its restriction need not preserve a constant target, but correcting this loss can increase variance. Window normalization is therefore a viable option in our framework, to be assessed together with the aggregation strategy. For an anchor $\bs$, smoothing takes place over neighbor locations in $\calW$, equivalently over displacements in $\calW-\bs$. In contrast, direct smoothing of pairs naturally introduces the common displacement domain $\calD_{\calW}$ and lag-dependent overlap areas. Normalizing over $\calD_{\calW}$ is possible, but does not impose the same anchor-specific mass condition as normalization over $\calW-\bs$. We focus on the anisotropic case; constrained isotropic estimation could also be obtained with suitable kernels and aggregation, which remains a direction for further work.

Let \(\lambda^{!\bs}(\bh)\) denote the reduced Palm intensity of \(X\) at
\(\bs+\bh\), given that there is a point at \(\bs\) \citep{daley2006introduction}. The new formalization exploits the fundamental relationship between the pcf of an SOIRS point process and the Palm-conditional-intensity function. Indeed, the second-order product density can be factorized as the product of the first-order marginal and Palm conditional intensities \citep{cox1980point, daley2006introduction, diggle2006spatio}:
\begin{equation*}
\lambda_2(\bs,\bs+\bh)=\lambda(\bs)\cdot\lambda^{!\bs}(\bh),
\qquad \bs\in \calW, \, \bh\neq\bzero.
\end{equation*}
The intensity-reweighted Palm intensity is therefore defined as
\begin{equation}
    \label{eq:pcfasrci}
    g(\bh)=\frac{\lambda_2(\bs,\, \bs+\bh)}{\lambda(\bs)\cdot\lambda(\bs+\bh)}=\frac{\lambda(\bs)\cdot\lambda^{!\bs}(\bh)}{\lambda(\bs)\cdot\lambda(\bs+\bh)}=\frac{\lambda^{!\bs}(\bh)}{\lambda(\bs+\bh)}:=\tilde{\lambda}^{!\bs}(\bh)\quad \forall\;\bs,\bs+\bh\in\calW,\, \bh\neq\bzero.
\end{equation}
Note that by the assumptions of SOIRS, it holds $\tilde{\lambda}^{!\bs}(\bh)=\tilde{\lambda}^{!}(\bh)$, whence being independent of where the typical/anchor point $\bs$ is located.
This reformulation highlights how the pcf is equivalent to a re-weighted version of the Palm conditional intensity function, paving the way to the estimation approach proposed below.

\subsection{Local estimation}
\label{sec:anypcf}
Since the focus of this paper is the non-parametric estimation of the pair correlation function, we assume in the sequel that the first-order intensity \(\lambda(\cdot)\) is known or has been estimated with negligible error. While not treated explicitly in theory, the effect of estimating it is investigated in the simulation study of Section \ref{sec:simstudy}. 
% The plug-in simulations retained in Section~\ref{sec:simstudy} belong to an earlier implementation and are explicitly marked as awaiting an update.
Following Equation \eqref{eq:pcfasrci}, any local estimator of the reweighted Palm intensity provides a local estimator of the pcf.
We can thus define a local estimator of the pair-correlation function at displacement $\bh$ given that the typical point is in any location $\bs\in \calW$ as identical to the estimator of the corresponding re-weighted conditional intensity function:
\begin{equation*}
    \hat{g}_{\bs}(\bh):=\hat{\tilde{\lambda}^{!\bs}}(\bh).
\end{equation*}
For an point pattern $x=\lcur\bx_1,\dots,\bx_n\rcur$, we can construct such a non-parametric estimator at displacement $\bh$ for any typical point $\bx_i\in x$ using a kernel smoothing approach:
\begin{equation}
\label{eq:localpcfest}
    \hat{g}_{\bx_i}(\bh)=\sum_{\bx_j\in X\setminus\lcur\bx_i\rcur}\frac{k_b\lrnd\bx_{j}\,;\,\bx_i+\bh\rrnd}{\lambda(\bx_{j})},\quad \bh\in\bbR^2,
\end{equation}
where $k_b\lrnd\cdot\,;\,\bs+\bh\rrnd$ is a kernel function with center in $\bs+\bh$ and bandwidth $b>0$. Note that, although the target is a displacement vector $\bh$, the kernel is written in absolute coordinates and centered at $\bx_i+\bh$. This facilitates keeping track of the underlying domain $\calW$, which is functional for properly characterizing the corresponding edge effects. However, one could equivalently write it as a kernel in displacement space centered at $\bh$ by shifting the domain from $\calW$ to $\calW-\bx_i$.
Throughout, sums over $X$ refer to $X\cap\calW$, and $n=N(\calW)$ is the original observed count. 
% Kernel specifications and any theoretical aggregation weights are deterministic. All integrals are assumed finite. For window-normalized kernels we require a strictly positive normalizing denominator at every anchor receiving nonzero weight; otherwise the estimator is undefined at that lag, or the anchors and weights must be restricted and renormalized explicitly. A zero kernel denominator is not replaced by a zero local estimate.
The expectation and bias of $\hat{g}_{\bx_i}(\bh)$ can be derived by adapting standard kernel smoothing arguments, and are presented in the following Proposition.
\begin{prop}
\label{prop:localpcfestbias}
Let $X$ be an SOIRS with $\lambda(\bs)>0$ on $\calW$. For a fixed anchor $\bs$, write
\begin{equation*}
\begin{aligned}
K_b(\calW;\bs+\bh)&:=\int_{\calW}k_b(\bu;\bs+\bh)\,d\bu,\\
\bolds{m}_1(\bs,\bh)&:=\int_{\calW}(\bu-\bs-\bh)k_b(\bu;\bs+\bh)\,d\bu,\\
m_2(\bs,\bh)&:=\int_{\calW}\|\bu-\bs-\bh\|^2 k_b(\bu;\bs+\bh)\,d\bu.
\end{aligned}
\end{equation*}
% The exact reduced Palm expectation is
% \begin{equation*}
% \bbE^{!\bs}\lsq\hat g_{\bs}(\bh)\rsq
% =\int_{\calW} k_b(\bu;\bs+\bh)g(\bu-\bs)\,d\bu.
% \end{equation*}
If $g$ is twice continuously differentiable with bounded Hessian, then:
\begin{equation*}
\bbE^{!\bs}\lsq\hat g_{\bs}(\bh)\rsq
=g(\bh)\cdot K_b(\calW;\bs+\bh)+\nabla g(\bh)^\top\bolds{m}_1(\bs,\bh)+\calO(m_2(\bs,\bh)).
\end{equation*}
Consequently,
\begin{equation*}
\calB_g(\hat g_{\bs}(\bh))=g(\bh)\cdot\lrnd K_b(\calW;\bs+\bh)-1\rrnd+\nabla g(\bh)^\top\bolds{m}_1(\bs,\bh)+\calO(m_2(\bs,\bh)).
\end{equation*}
% where
% \begin{equation*}
% \bolds{m}_1(\bs,\bh)=\int_{\calW}\bu k_b(\bu;\bs+\bh)\,d\bu
% -(\bs+\bh)K_b(\calW;\bs+\bh).
% \end{equation*}
% The same expressions apply to corrected kernels, using their corresponding moments. When the contributing displacements include zero, the smoothness assumption concerns an extension of $g$ there.
\end{prop}
\begin{proof}
See Appendix \ref{app:prooflocalpcfestbias}
\end{proof}
Proposition \ref{prop:localpcfestbias} separates the effect of window mass from the first centered kernel moment and the usual higher-order smoothing terms. For a symmetric unit-mass kernel on $\bbR^2$, the zeroth- and first-order terms vanish in the absence of boundaries, although second-order smoothing bias generally remains. On $\calW$, these terms depend on the kernel and its interaction with the window.
One way to eliminate the zeroth-order local bias is to normalize at the target location. An alternative is a correction at the data location, as in boundary kernel estimation \citep{jones1993simple}. We consider both alternatives:
\begin{equation*}
k^*_b(\bx;\bs+\bh)=\frac{k_b(\bx;\bs+\bh)}{K_b(\calW;\bs+\bh)},
\qquad
k^{*\ell}_b(\bx;\bs+\bh)=\frac{k_b(\bx;\bs+\bh)}{K_b(\calW;\bx)},
\end{equation*} 
expanding the set of local estimators by introducing two alternative edge-corrected local estimators:
\begin{equation}
\label{eq:localpcfest2}
    \hat{g}^*_{\bx_i}(\bh)=\sum_{\bx_j\in X\setminus\lcur\bx_i\rcur}\frac{k^*_b\lrnd\bx_{j}\,;\,\bx_i+\bh\rrnd}{\lambda(\bx_{j})},\quad \hat{g}^{*\ell}_{\bx_i}(\bh)=\sum_{\bx_j\in X\setminus\lcur\bx_i\rcur}\frac{k^{*\ell}_b\lrnd\bx_{j}\,;\,\bx_i+\bh\rrnd}{\lambda(\bx_{j})},\quad \bh\in\bbR^2.
\end{equation}
Note that neither of the two guarantees better estimation performance compared to the naive unnormalized estimator in terms of the Mean Integrated Square Error (MISE), which depends not only on zeroth order bias but also on higher order terms and variance. 
For instance, the first-order bias can become relevant when $\bs+\bh$ lies near the boundary and normalization concentrates the remaining mass away from that target. These issues can motivate anchor restrictions, adaptive bandwidths or asymmetric boundary kernels \citep{abramson1982bandwidth, bouezmarni2010nonparametric, MARSHALL2010949, FUNKE2015148}. In the sequel, we retain fixed-bandwidth kernels and treat window correction as an optional component.

Deriving the variance of the proposed local estimator is not trivial under general point process assumptions. If we further assume that the underlying point process is a Poisson process, we can exploit independence to derive the following result about the variance of the local estimator.
\begin{prop}
\label{prop:localpcfestvar}
Let $x=\lcur\bx_1,\dots,\bx_n\rcur$ be a realization on $\calW\subset\bbR^2$ of a non-homogeneous Poisson process $X$ with first-order intensity \(\lambda(\bs)>0,\,\bs\in\calW\). The variance of the local estimator of the pcf $\hat{g}_{\bx_i}(\bh)$ given that there is a point at $\bx_i$ is:
    \begin{equation*}
\bbV^{!\bx_i}\lsq\hat{g}_{\bx_i}(\bh)\rsq=\int_{\calW}\frac{k_{b}\lrnd\bu\,;\,\bx_i+\bh\rrnd^2}{\lambda(\bu)} d\bu.
    \end{equation*}
   In particular, for a fixed window $|\calW|<\infty$ and $\inf_{\bu\in\calW}\lambda(\bu)\rightarrow\infty$ we have:
    \begin{equation*}
        \bbV^{!\bx_i}\lsq\hat{g}_{\bx_i}(\bh)\rsq\rightarrow 0,
    \end{equation*}
\end{prop}
\begin{proof}
See Appendix \ref{app:prooflocalpcfestvar}
\end{proof}
Proposition \ref{prop:localpcfestvar} shows that local Poisson variance vanishes under infill asymptotics for a fixed square-integrable kernel. 
% When the bandwidth also shrinks, additional rate conditions are needed; for a regular two-dimensional kernel under $\lambda_t=t\lambda_0$, the local variance is typically of order $(t b_t^2)^{-1}$ away from problematic boundaries.
Note that target normalization of the kernel multiplies the local variance by $K_b(\calW;\bs+\bh)^{-2}$, which is at least one, and the data-location correction also increases the pointwise kernel weights when $K_b(\calW;\bu)\leq1$. These variance costs must be compared with the different bias effects of the corrections. 
% For homogeneous Poisson processes, the variance simplifies to $\lambda^{-1}\int_{\calW}k_b(\bu;\bs+\bh)^2\,d\bu$.

\subsection{Global estimation}
\label{subsec:globalest}
For any realization of a point process $X$ observed on a bounded domain $\calW$, it is possible to compute many different local estimators as in Equation \eqref{eq:localpcfest} for each point $\bx_i\in X$.
All following derivations will refer to the standard local estimator of Equation \eqref{eq:localpcfest}, but that any edge-corrected local estimator could be plugged in using the corresponding kernel moments, and assuming that all denominators are positive and all integrals are finite. 
The local estimators indirectly provide multiple estimates of the global pair-correlation function $g(\bh)$. To obtain a more robust estimate of the pcf, we can pool all these estimators by scaling their sum by the expected number of anchors in any realization $X\subset \calW$:
\begin{equation}
    \label{eq:globalpcfest}
    \hat{g}(\bh)=\frac{1}{\Lambda(\calW)}\cdot \sum_{\bx_i\in X}\hat{g}_{\bx_i}(\bh)=\frac{1}{\Lambda(\calW)}\cdot \sum_{\bx_i\in X}\sum_{\bx_j\in X\setminus\lcur\bx_i\rcur}\frac{k_b\lrnd\bx_{j}\,;\,\bx_i+\bh\rrnd}{\lambda(\bx_j)}.
\end{equation}
This aggregate estimator inherits the bias and variance from the original local ones, with their contribution determined by the underlying first-order intensity. In particular, we can derive the following results.
\begin{prop}
\label{prop:globalpcfestbias}
    Let $x=\lcur\bx_1,\dots,\bx_n\rcur$ be a realization on $\calW\subset\bbR^2$ of an SOIRS point process $X$ such that its first-order intensity function $\lambda(\bs)>0,\,\bs\in \calW$ and its pcf \(g(\bh)\) is twice continuously differentiable in a neighborhood of \(\bh\). The bias of the global estimator of the pcf $\hat{g}(\bh)$ given in Equation \eqref{eq:globalpcfest} is the expected bias of the local estimators $\hat{g}_{\bs}(\bh)$ across realizations of $X$ in $\calW$:
    \begin{equation*}
        \begin{aligned}
\calB_{g}\lrnd\hat{g}(\bh)\rrnd&:=\bbE\lsq\hat{g}(\bh)\rsq-g(\bh)=\frac{1}{\Lambda(\calW)}\cdot \int_\calW \calB_{g}\lrnd\hat{g}_{\bs}(\bh)\rrnd\cdot \lambda(\bs)\,d\bs .
        \end{aligned}
    \end{equation*}
\end{prop}
\begin{proof}
See Appendix \ref{app:proofglobalpcfestbias}
\end{proof}
Combining Propositions \ref{prop:globalpcfestbias} and \ref{prop:localpcfestbias} gives
\begin{equation*}
\begin{aligned}
\calB_g(\hat g(\bh))&=g(\bh)\cdot\lrnd \frac{1}{\Lambda(\calW)}
\int_{\calW}K_b(\calW;\bs+\bh)\cdot\lambda(\bs)\,d\bs-1\rrnd+\\
&\qquad +\frac{\nabla g(\bh)^\top}{\Lambda(\calW)}
\int_{\calW}\bolds{m}_1(\bs,\bh)\cdot\lambda(\bs)\,d\bs
+\calO\left(\frac{1}{\Lambda(\calW)}\int_{\calW}m_2(\bs,\bh)\cdot\lambda(\bs)\,d\bs\right),
\end{aligned}
\end{equation*}
provided the Hessian bound is uniform over the contributing anchors and displacements. 
% Increasing intensity alone does not remove the zeroth-order term: under $\lambda_t=t\lambda_0$, the factor $t$ cancels from this expression. 
Note that for an uncorrected translation kernel concentrating at $\bh\neq\bzero$, we have that $K_b(\calW;\bs+\bh)$ is well defined and equal to $1$ when $b\rightarrow 0$ only for $\bs+\bh\in\calW$, hence $\bs\in\calW$. Therefore, the actual asymptotic expectation of the global estimator for $b\rightarrow 0$ is:
\begin{equation*}
\bbE\lsq\hat g(\bh)\rsq\longrightarrow
 g(\bh)\cdot \frac{\Lambda(\calW_{\bh})}{\Lambda(\calW)}
\quad\text{as }b\rightarrow0,
\end{equation*}
suggesting $\Lambda(\calW)/\Lambda(\calW_{\bh})$ as a possible re-scaling factor that could improve the bias properties of the proposed estimator.

% The interaction between local smoothing and aggregation can also be expressed exactly through an \textit{effective global smoothing kernel}. Changing variables to $\bv=\bu-\bs$, we obtain
% \begin{equation}
% \label{eq:effectiveglobal_unweighted}
% \begin{aligned}
% \bbE\lsq\hat g(\bh)\rsq&=\int_{\calD_{\calW}}Q_{\bh}(\bv)g(\bv)\,d\bv,\\
% Q_{\bh}(\bv)&=\frac{1}{\Lambda(\calW)}\int_{\calW_{\bv}}
% \lambda(\bs)k_b(\bs+\bv;\bs+\bh)\,d\bs.
% \end{aligned}
% \end{equation}
% Thus global constant preservation is equivalent to $\int Q_{\bh}(\bv)\,d\bv=1$. Target normalization ensures this for the unweighted estimator when it is defined at all contributing anchors. Other local specifications may achieve a different bias--variance balance, and are not excluded from the framework.
The derivation of the variance of the aggregate global estimator of the pcf is non-trivial, as the various estimators are not independent of one another since they share common points. Nevertheless, we are able to derive the following result under the Non-Homogeneous Poisson Process assumption.
\begin{prop}
\label{prop:globalpcfestvar}
Let $X$ be a Non-Homogeneous Poisson process with positive intensity on $\calW$. For a deterministic nonnegative kernel for which the following integrals are finite, the variance of Equation \eqref{eq:globalpcfest} is:
\begin{equation*}
\begin{aligned}
\bbV\lsq\hat g(\bh)\rsq&=\frac{1}{\Lambda(\calW)^2}\cdot \left[
\int_{\calW}K_b(\calW;\bs+\bh)^2\cdot\lambda(\bs)\,d\bs+\int_{\calW}\frac{1}{\lambda(\bs)}
\left(\int_{\calW}k_b(\bs;\bu+\bh)\cdot \lambda(\bu)\,d\bu\right)^2\,d\bs+\right .\\
&\qquad +2\int_{\calW}K_b(\calW;\bs+\bh)
\int_{\calW}k_b(\bs;\bu+\bh)\cdot \lambda(\bu)\,d\bu\,d\bs+\\
&\qquad \left.+\int_{\calW}\lambda(\bs)\int_{\calW}
\frac{k_b(\bu;\bs+\bh)^2}{\lambda(\bu)}\,d\bu\,d\bs+\iint_{\calW^2}k_b(\bu;\bs+\bh)\cdot k_b(\bs;\bu+\bh)\,d\bu\,d\bs\right]
\end{aligned}
\end{equation*}
For a fixed bounded kernel on a fixed finite window $|\calW|<\infty$ and $\inf_{\calW}\lambda\rightarrow\infty$, this variance tends to zero. 
\end{prop}
\begin{proof}
See Appendix \ref{app:proofglobalpcfestvar}
\end{proof}
The global Poisson variance also tends to zero under the stated fixed-kernel infill conditions. The five terms in Proposition \ref{prop:globalpcfestvar} arise from: (i) pairs sharing an anchor, weighted by its local kernel mass; (ii) pairs sharing a neighbor; (iii) a point acting as an anchor in one pair and a neighbor in another; (iv) identical ordered pairs; and (v) reciprocal ordered pairs.

\subsection{Re-weighting strategies}
\label{subsec:reweight}
The proposed aggregate estimator of the pcf in Equation \eqref{eq:globalpcfest} represents just one possible way of averaging the multiple local estimators arising from the observed point pattern. We can generalize the formula by considering a deterministic nonnegative weighting function $w(\cdot,\bh)$ with finite positive normalizing integral to assign weights to each local estimator. We can then rescale it into a measurable weighting function:
\begin{equation*}
    w^*(\bs,\bh):=\frac{w(\bs,\bh)}{\int_{\calW}w(\bu,\bh)\,\Lambda(d\bu)},
\end{equation*}
such that $\int_\calW w^*(\bu,\bh)\,\Lambda(d\bu)=1$.
The consideration of such weighting would yield the following estimator:
\begin{equation}
    \label{eq:globalpcfest_rew}
    \hat{g}_w(\bh)=\sum_{\bx_i\in X}w^*(\bx_i,\bh)\cdot\hat{g}_{\bx_i}(\bh),
\end{equation}
which has expectation equal to the weighted average of the local estimators:
\begin{equation}
    \label{eq:globalpcfest_rewExp}
    \bbE\lsq\hat{g}_w(\bh)\rsq=\int_\calW w^*(\bs,\bh)\cdot \bbE^{!\bs}\lsq\hat{g}_{\bs}(\bh)\rsq \, \Lambda(d\bs),
\end{equation} 
and hence the bias equals the weighted average of the local estimators' biases \footnote{Note that this weighting strategy corresponds to defining a pairwise kernel estimator with effective kernel $q_b(\bs, \bu, \bh)=w^*(\bs,\bh)\cdot k_b(\bu; \bs+\bh)$, so that $\hat{g}_w(\bh)=\sum_{\bx_i\in X}\sum_{\bx_j\in X\setminus {\bx_i}} q(\bx_i, \bx_j, \bh)/\lambda(\bx_j)$.}. 
% Equivalently,
% \begin{equation}
% \label{eq:effectiveglobal_weighted}
% \begin{aligned}
% \bbE\lsq\hat g_w(\bh)\rsq&=\int_{\calD_{\calW}}Q_{w,\bh}(\bv)g(\bv)\,d\bv,\\
% Q_{w,\bh}(\bv)&=\int_{\calW_{\bv}}w^*(\bs,\bh)\lambda(\bs)
% k_b(\bs+\bv;\bs+\bh)\,d\bs.
% \end{aligned}
% \end{equation}
Its mass and centered moments determine the global bias expansion. This identity shows why local window normalization and global constant preservation should be distinguished, and why empirical or data-dependent weights require a separate argument.
In particular, if the local estimators are unbiased, the weighted estimator is unbiased for any such normalized weighting functions $w^*(\cdot)$.
When unbiasedness of all estimators cannot be achieved, one could consider weighting functions that reduce the importance of biased local estimators in favor of unbiased ones.

However, bias is not the only thing that matters. Ideally, we would also like to control the overall variance and, considering that local estimators share observations, their covariance might have a major impact on the global estimator given in Proposition \ref{prop:globalpcfestvar}.
One natural idea to reduce the redundancy consists of re-weighting inversely proportional to the intensity evaluated at the anchor point:
\begin{equation*}
    w_{\lambda}(\bs)= \frac{1}{\lambda(\bs)}.
\end{equation*}
Such an approach would down-weight the importance of anchor points located in areas of high intensity and up-weight that of anchor points located in areas of low intensity. The immediate effect is that overly-represented and poorly represented portions of the domain $\calW$ get rebalanced when estimating $g(\bh)$. While the unweighted version is \textit{agnostic}, in the sense that it assigns the same importance to all points in $X$, the re-weighted version assigns equal importance to all locations in $\calW$. When considering such a re-weighting strategy, we get the following estimator:
\begin{equation}
\label{eq:globalpcfest_rewlambda}
\begin{aligned}
    \hat{g}_{\lambda}(\bh)&=\sum_{\bx_i\in X}w^{*}_{\lambda}(\bx_i)\cdot\hat{g}_{\bx_i}(\bh)=\sum_{\bx_i\in X}\frac{\frac{1}{\lambda(\bx_i)}}{\int_{\calW} \frac{1}{\lambda(\bs)}\,\Lambda(d\bs)}\cdot\hat{g}_{\bx_i}(\bh)=\\
    &=\frac{1}{\left|\calW\right|}\cdot\sum_{\bx_i\in X}\frac{1}{\lambda(\bx_i)}\cdot\hat{g}_{\bx_i}(\bh).
\end{aligned}
\end{equation}
For the same translation kernel, Equation \eqref{eq:globalpcfest_rewlambda} equals the pairwise intensity-weighted estimator in Equation \eqref{eq:anispcfclas} before edge correction. Local correction can then be chosen separately.

Such a weighting strategy does not account for the bias of each local estimator. For instance, regions of low intensity might be close to the border, where boundary bias can be larger.
If we also want to keep under control the bias of our global estimator on the bounded domain $\calW$, it is natural to consider only anchor points such that $\bx_i+\bh\in \calW$  for the estimation of $g(\bh)$. 
Let's define the border weighting function as $w_b(\bs,\bh):=I_{\calW_{\bh}}(\bs)$, and obtain:
\begin{equation}
\label{eq:globalpcfest_rewbord}
\begin{aligned}
    \hat{g}_b(\bh)&=\sum_{\bx_i\in X}w^*_{b}(\bx_i,\bh)\cdot\hat{g}_{\bx_i}(\bh)=\sum_{\bx_i\in X}\frac{I_{\calW_{\bh}}(\bx_i)}{\int_{\calW} I_{\calW_{\bh}}(\bs)\,\Lambda(d\bs)}\cdot\hat{g}_{\bx_i}(\bh)=\\
    &=\frac{1}{\Lambda(\calW_{\bh})}\cdot\sum_{\bx_i\in X}I_{\calW_{\bh}}(\bx_i)\cdot \hat{g}_{\bx_i}(\bh).
\end{aligned}
\end{equation}
The translated and intersected domain $\calW_{\bh}$ also appears in the \textit{translation} edge correction adopted in the customary estimator of the anisotropic pair-correlation function \citep{baddeley2016spatial}, and recovers the scaling factor we already identified for a shrinking bandwidth in Section \ref{subsec:globalest}. 
This correspondence becomes even more evident if we consider the two re-weighting strategies in combination, using:
\begin{equation*}
    w_{b,\lambda}(\bs,\bh)= \frac{I_{\calW_{\bh}}(\bs)}{\lambda(\bs)},
\end{equation*}
which leads to:
\begin{equation}
\label{eq:globalpcfest_rewbordlambda}
\begin{aligned}
    \hat{g}_{b, \lambda}(\bh)&=\sum_{\bx_i\in X}w^{*}_{b,\lambda}(\bx_i,\bh)\cdot\hat{g}_{\bx_i}(\bh)=\sum_{\bx_i\in X}\frac{\frac{I_{\calW_{\bh}}(\bx_i)}{\lambda(\bx_i)}}{\int_{\calW} \frac{I_{\calW_{\bh}}(\bs)}{\lambda(\bs)}\,\Lambda(d\bs)}\cdot\hat{g}_{\bx_i}(\bh)=\\
    &=\frac{1}{\left|\calW_{\bh}\right|}\cdot\sum_{\bx_i\in X}\frac{I_{\calW_{\bh}}(\bx_i)}{\lambda(\bx_i)}\cdot\hat{g}_{\bx_i}(\bh)=\frac{1}{\left|\calW_{\bh}\right|}\cdot\sum_{\bx_i\in X}\frac{I_{\calW_{\bh}}(\bx_i)}{\lambda(\bx_i)}\cdot\sum_{\bx_j\in x\setminus\lcur\bx_i\rcur}\frac{k_b\lrnd\bx_{j}\,;\,\bx_i+\bh\rrnd}{\lambda(\bx_{j})}.
\end{aligned}
\end{equation}
This formula is even closer to the customary estimator of the anisotropic pcf reported in Equation \eqref{eq:anispcfclas} with a translation edge correction. However, such correction acts globally on all anchor points through $|\calW_{\bh}|$, rather than separately on every single pair through $|\calW_{\bx_j-\bx_i}|$. 

As for the local correction proposed for intensity estimation by \cite{jones1993simple}, a lag-dependent weighting factor can alternatively be evaluated at the observed displacement and moved inside the local sum. The following result characterizes this change for smooth weights.
\begin{lemma}
\label{prop:internalreweight}
Let $X$ be an SOIRS point process observed on $\calW$, and consider a normalized re-weighting strategy $w^*(\bs,\bh)$ satisfying $\int_{\calW}w^*(\bs,\bh)\lambda(\bs)\,d\bs=1$.
Define
\begin{equation}
\label{eq:globalpcfest_rew_I}    
    \hat g_w^I(\bh)=\sum_{\bx_i\in X}
      \sum_{\bx_j\in X\setminus\{\bx_i\}}
      w^*(\bx_i,\bx_j-\bx_i)\cdot 
      \frac{k_b(\bx_j;\bx_i+\bh)}{\lambda(\bx_j)}
\end{equation}
and suppose $g$ and $w^*(\bs,\cdot)$ have the smoothness and integrability needed for a uniform second-order Taylor bound over all contributing displacements. Then:
\begin{equation*}
    \begin{aligned}
    \bbE\{\hat g_w^I(\bh)\}-\bbE\{\hat g_w(\bh)\}
    =&g(\bh)\int_{\calW}
        \nabla_{\bh}w^*(\bs,\bh)^\top
        \bolds{m}_1(\bs,\bh)\lambda(\bs)\,d\bs+\calO\left(
         \int_{\calW}m_2(\bs,\bh)\lambda(\bs)\,d\bs
         \right).
\end{aligned}
\end{equation*}

Consequently, the two estimators share the same zeroth-order
approximation, but generally have different first-order bias.
\end{lemma}
\begin{proof}
See Appendix \ref{app:internalreweight}.
\end{proof}
% The border indicator is discontinuous in displacement, so the smooth-weight approximation does not apply to it. 
% Its internal version is instead handled directly through Equation \eqref{eq:effectiveglobal_internal}.

In particular, the customary estimator is recovered exactly by taking the uncorrected translation kernel and evaluating the combined border--intensity weight at each observed displacement:
\begin{equation*}
w^*_{b,\lambda}(\bs,\bv)=\frac{I_{\calW_{\bv}}(\bs)}{\lambda(\bs)\cdot |\calW_{\bv}|}.
\end{equation*}
For every observed pair, $\bx_i\in\calW$ and $\bx_i+\bx_{ji}=\bx_j\in\calW$, so $I_{\calW_{\bx_{ji}}}(\bx_i)=1$. Therefore,
\begin{equation}
\label{eq:globalpcfest_rew_bord_int_cust}
\hat g^I_{b,\lambda}(\bh)=\sum_{\bx_i\in X}\sum_{\bx_j\in X\setminus\{\bx_i\}}
\frac{k_b(\bx_j;\bx_i+\bh)}{\lambda(\bx_i)\cdot\lambda(\bx_j)\cdot|\calW_{\bx_{ji}}|}.
\end{equation}
Our derivations show that the customary estimator is just one possible aggregate estimator with a non-normalized kernel and a specific choice of weighting function. In particular, the simulation study of Section \ref{sec:simstudy} shows that the naive border weighting strategy provides better empirical performance across a wide set of scenarios.

\subsection{Calibration to point pattern size}

The preceding bias and variance describe the unconditional sampling distribution of a point process with known intensity. Conditioning on its original count $N(\calW)=n$ yields different properties and motivates an alternative size calibration. 
% A single observed realization does not invalidate the unconditional analysis; conditioning is a choice that separates count variation from variation in locations. 
Under Poisson assumptions, this separation is explicit. The correction below removes the count-dependent factor in the conditional expectation, while leaving any kernel-related bias unchanged.

% This can be achieved by reasoning in terms of the behavior of the point pattern given the observed size $N$.
Let $X\sim NHPP(\lambda(\cdot))$ over region $\calW\subseteq\bbR^2$.
If we condition on the number of points of the pattern $n$, then the distribution of the locations given $n$ is the normalized version of the $1$-st order intensity $\lambda(\cdot)$. In formulas, we have that $X\given (N=n)$ is a collection of $n$ locations $(\bX_1,\dots,\bX_n)$ such that:
\begin{equation}
    \label{eq:distcondN}
    \bX_i\given N=n\,\overset{iid}{\sim}\, f(\cdot)=\frac{\lambda(\cdot)}{\int_{\calW}\lambda(\bu)\,d\bu}.
\end{equation}
In a $NHPP$, this also holds for the conditional distribution of the $n-1$ remaining points given that there is some point at location $\bx\in \calW$, with:
\begin{equation}
    \label{eq:distcondNcondx}
    \bnu_j=\bX_j-\bx\given \bx,N=n\,\overset{iid}{\sim}\, f_c(\cdot\given\bx),
\end{equation}
with $f_c(\bnu\given\bx)=\lambda(\bx+\bnu)/\Lambda(\calW)$ for $\bnu\in\calW-\bx$.
Hence, the density of two labeled distinct locations conditional on $N=n$ is
\begin{equation}
\label{eq:doubledist}
f_2(\bx,\bx+\bnu)=f(\bx)\cdot f_c(\bnu\given\bx)=\frac{\lambda(\bx)\cdot \lambda(\bx+\bnu)}{\Lambda(\calW)^2}.
\end{equation}

If we work conditionally on the number of realized events of the point pattern $n$, then the derivations of bias and variance for the conditional intensity function estimator in Equation \eqref{eq:localpcfest} are different.

\begin{prop}
\label{prop:localpcfest_condbias}
    Let $x=\lcur\bx_1,\dots,\bx_n\rcur$ be a realization on $\calW\subset\bbR^2$ of $X \sim NHPP(\lambda(\cdot))$ such that its first-order intensity function $\lambda(\bs)>0,\,\bs\in \calW$ and Palm conditional intensity function $\lambda^{!\bs}(\bh)=\lambda(\bs+\bh),\,\bs+\bh\in\calW$.\\
    Conditional on an anchor $\bx_i$ and the original count $N=n$, the expected value is:
    \begin{equation*}
        \begin{aligned}
            \bbE^{!\bx_i}\lsq\hat{g}_{\bx_i}(\bh)\, \left| \, N=n\right.\rsq=\frac{n-1}{\Lambda(\calW)}\cdot\bbE^{!\bx_i}\lsq\hat{g}_{\bx_i}(\bh)\rsq=\frac{n-1}{\Lambda(\calW)}\cdot K_b(\calW;\bx_i+\bh).
        \end{aligned}
    \end{equation*}
\end{prop}
\begin{proof}
See Appendix \ref{app:prooflocalpcfest_condbias}
\end{proof}
% The notation on the left refers to the original count including the anchor; conditioning the reduced process count itself to be $n$ would give a different factor. 
For $n\geq2$, the conditional expectation becomes its unconditional Palm value by
\begin{equation}
\label{eq:localpcfest_cond}
\hat g^{(2)}_{\bx_i}(\bh)=\frac{\Lambda(\calW)}{n-1}\cdot \hat g_{\bx_i}(\bh).
\end{equation}
Its conditional expectation is $K_b(\calW;\bx_i+\bh)$ under Poisson Process assumptions as $g=1$. Therefore, unbiasedness of this estimator holds for the target-normalized kernel, wherever it is defined.

The same conditioning can be considered when evaluating the expected value of the global $\hat{g}(\cdot)$ as given in Equation \eqref{eq:globalpcfest}.
\begin{lemma}
\label{prop:globalpcfest_condexp}
    Let $x=\lcur\bx_1,\dots,\bx_n\rcur$ be a realization on $\calW\subset\bbR^2$ of $X \sim NHPP(\lambda(\cdot))$ such that its first-order intensity function $\lambda(\bs)>0,\,\bs\in \calW$ and Palm conditional intensity function $\lambda^{!\bs}(\bh)=\lambda(\bs+\bh),\,\bs+\bh\in\calW$.\\
    The expected value of the estimator of $\hat{g}(\cdot)$ as given in Equation \eqref{eq:globalpcfest} conditional on a given size $N=n$ is:
    \begin{equation*}
        \begin{aligned}
            \bbE\lsq\hat{g}(\bh)\,\left| \, N=n\right.\rsq=\frac{n\cdot (n-1)}{\Lambda(\calW)^2}\cdot  \bbE\lsq \hat{g}(\bh)\rsq.
        \end{aligned}
    \end{equation*}
\end{lemma}
\begin{proof}
See Appendix \ref{app:proofglobalpcfest_condexp}
\end{proof}
Replacing each local estimate by Equation \eqref{eq:localpcfest_cond} removes the factor $(n-1)/\Lambda(\calW)$, but aggregation with $1/\Lambda(\calW)$ leaves the factor $n/\Lambda(\calW)$. Correcting both yields
\begin{equation}
\label{eq:globalpcfest_cond}
\hat g^{(2)}(\bh)=\frac1n\sum_{i=1}^n\hat g^{(2)}_{\bx_i}(\bh)
=\frac{\Lambda(\calW)^2}{n(n-1)}\hat g(\bh),\qquad n\geq2.
\end{equation}
For each $n$,
\begin{equation*}
\bbE\lsq\hat g^{(2)}(\bh)\given N=n\rsq
=\frac{1}{\Lambda(\calW)}\int_{\calW}\lambda(\bs)K_b(\calW;\bs+\bh)\,d\bs
=\bbE\lsq\hat g(\bh)\rsq.
\end{equation*}
Thus, size calibration preserves the original unconditional expectation and is exactly unbiased for $g=1$ only when the effective global kernel has unit mass. 
% We leave calibrated estimates undefined for $n<2$, rather than extending this conditional result by assigning them zero.

% The same exact argument applies to any deterministic ordered-pair contribution $F_{\bh}$. With fixed intensity and kernel, write
% \begin{equation*}
% T(\bh)=\sum_{i\neq j}F_{\bh}(\bX_i,\bX_j),\qquad
% T_{\mathrm{cal}}(\bh)=\frac{\Lambda(\calW)^2}{n(n-1)}T(\bh).
% \end{equation*}
% Then $\bbE(T_{\mathrm{cal}}\given N=n)=\bbE(T)$. In particular, this gives a count-calibrated customary estimator for a matched comparison. Count normalization of this form is already familiar in conventional second-order estimation \citep{baddeley2016spatial}; its role here is to connect the local and global constructions.

The calibrated estimator can be extended to consider re-weighting stragies by adopting an empirical normalization of the aggregation weights. For any of the re-weighting strategies introduced in Section \ref{subsec:reweight}, we can define the empirically normalized weights as:
\begin{equation*}
    \bar w_i(\bh)=\frac{w(\bx_i,\bh)}{\sum_{j=1}^n w(\bx_j,\bh)}
\end{equation*}
and define a re-weighted calibrated estimator as:
\begin{equation}
\label{eq:globalpcfest_cond_rew}
\begin{aligned}
\hat g_w^{(2)}(\bh)&=\sum_{i=1}^n\bar w_i(\bh)\cdot \hat g^{(2)}_{\bx_i}(\bh),\\
\end{aligned}
\end{equation}
which has bias equal to the weighted average of the biases of the local calibrated estimators.

\section{Simulation study}
\label{sec:simstudy}

We now assess the performance of the proposed estimators through simulation experiments. The design of the study is intended to compare the effects of local kernel correction, aggregation, and size calibration under selected scenarios. We first compare the proposed estimators with the customary estimator under Poisson processes (Sections~\ref{subsec:simPP} and~\ref{subsec:simPP_lambdaest}) and then examine their performance under log-Gaussian Cox processes (Section~\ref{subsec:simlgcp}). We consider the following set of global estimators:
\begin{itemize}
    \item $\hat{g}$: proposed unweighted estimator \eqref{eq:globalpcfest}
    \item $\hat{g}_w$: proposed re-weighted estimator with weights $w_\lambda$ \eqref{eq:globalpcfest_rewlambda}, $w_b$ \eqref{eq:globalpcfest_rewbord}, and $w_{b,\lambda}$ \eqref{eq:globalpcfest_rewbordlambda}
    \item $\hat{g}^I_{w}$: proposed re-weighted estimators with internal re-weighting \eqref{eq:globalpcfest_rew_I} for weights $w_b$ and $w_{b,\lambda}$
    \item $\hat{g}^{(2)}$: proposed count-calibrated estimator \eqref{eq:globalpcfest_cond}
    \item $\hat{g}^{(2)}_w$: proposed count-calibrated estimator with re-weighting \eqref{eq:globalpcfest_cond_rew} for weights $w_\lambda$, $w_b$ and $w_{b,\lambda}$
\end{itemize}
Each estimator is evaluated using the uncorrected, target- and data-normalized kernels. Recall that $\hat g^I_{b,\lambda}$ with the uncorrected kernel coincides with the customary translation-corrected estimator of the anisotropic pcf and serves as the main benchmark.

\begin{figure}
    \centering
    \begin{subfigure}[b]{.23\textwidth}
        \centering
        \includegraphics[width=0.9\linewidth]{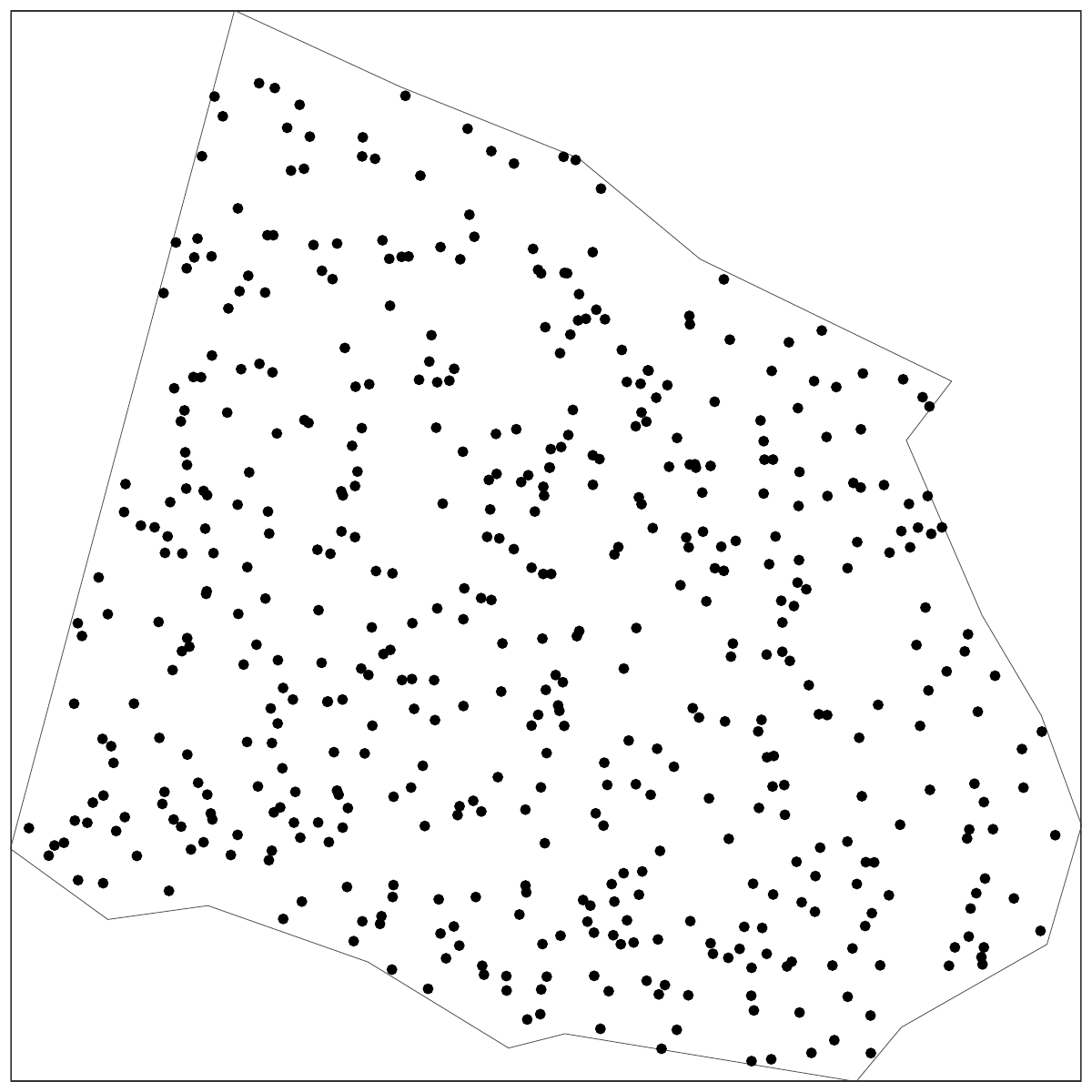}
        \caption{}
    \end{subfigure}
    \begin{subfigure}[b]{.23\textwidth}
        \centering
        \includegraphics[width=0.9\linewidth]{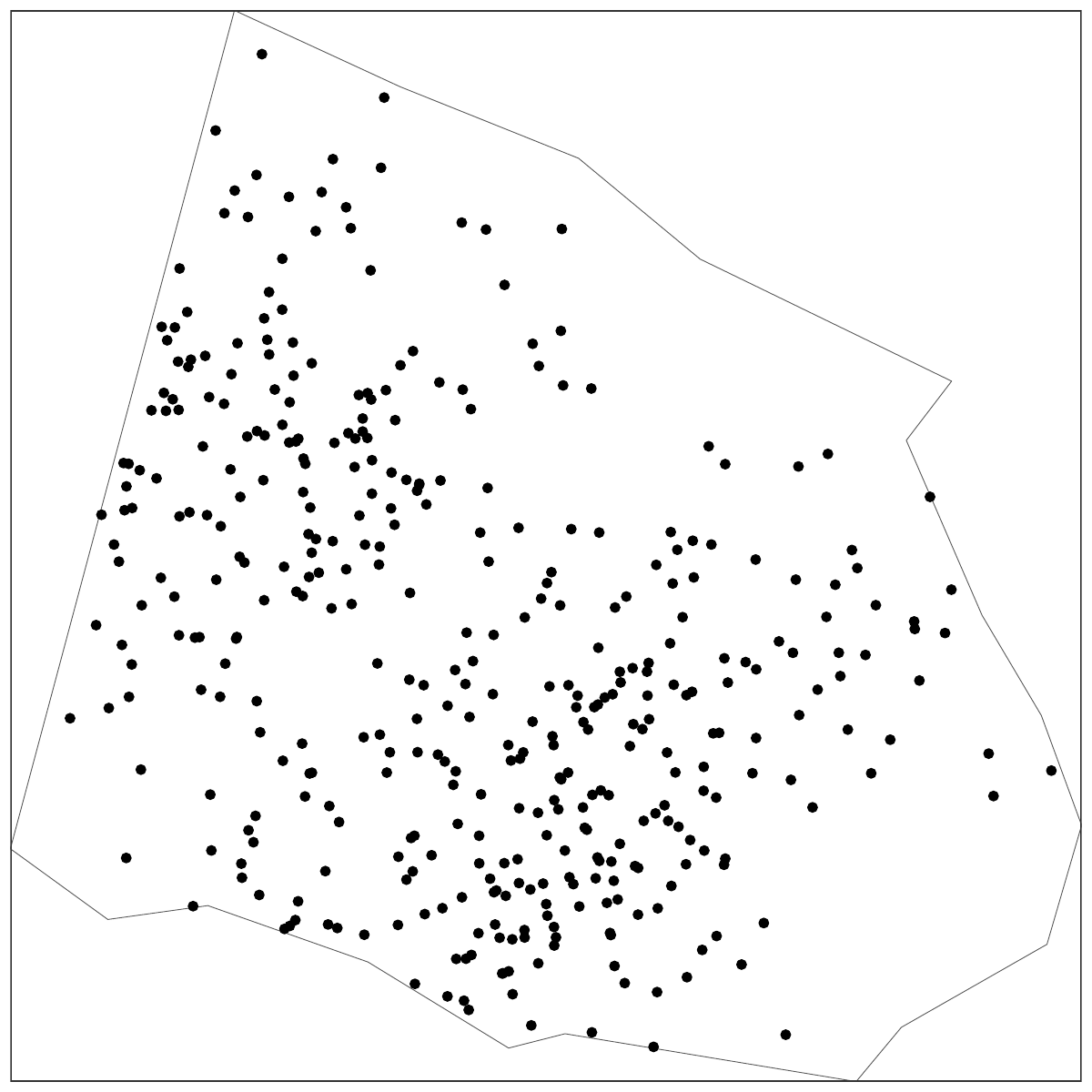}
        \caption{}
    \end{subfigure}
    \begin{subfigure}[b]{.23\textwidth}
        \centering
        \includegraphics[width=0.9\linewidth]{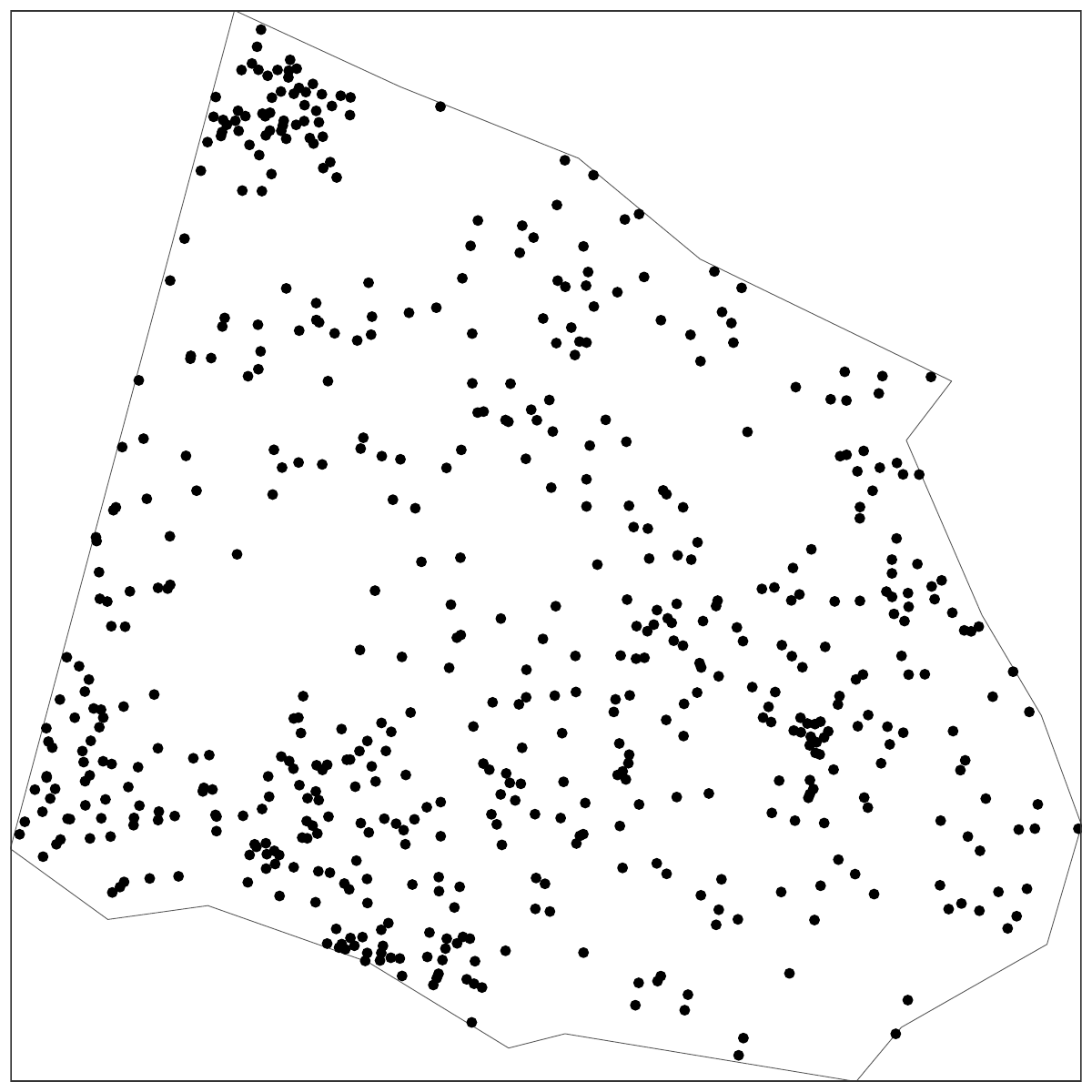}
        \caption{}
    \end{subfigure}
    \begin{subfigure}[b]{.23\textwidth}
        \centering
        \includegraphics[width=0.9\linewidth]{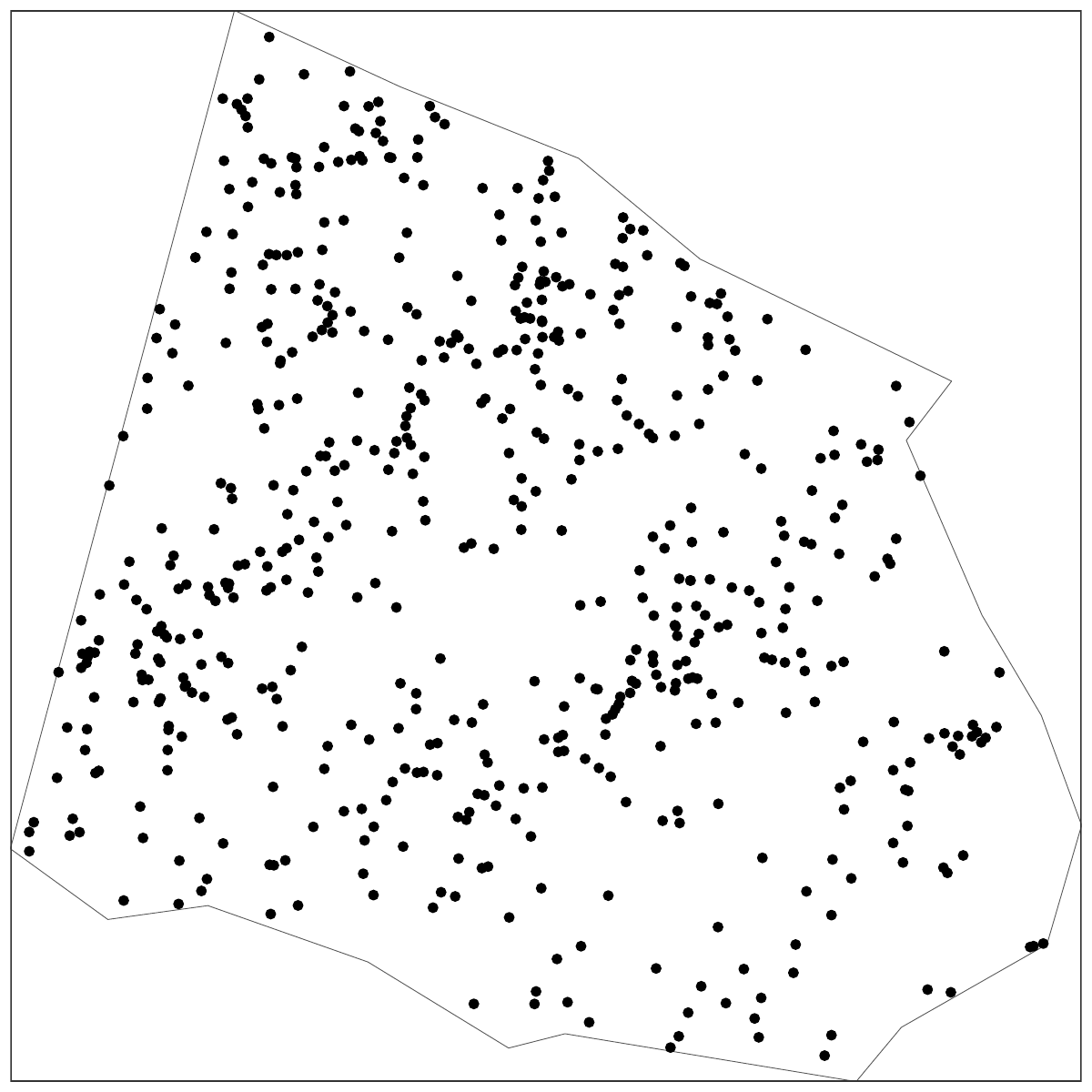}
        \caption{}
    \end{subfigure}
    \caption{Example of simulated point patterns with $\Lambda(\calW) \approx 500$: (a) HPP, (b) NHPP, (c) LGCP  and (d) LGCP$_a$ in the considered spatial domain.}
    \label{fig:simppex}
\end{figure}

We simulate data from a Homogeneous Poisson Process (HPP), a Non-Homogeneous Poisson Process (NHPP), an isotropic Log-Gaussian Cox Process (LGCP), and an anisotropic Log-Gaussian Cox Process (LGCP$_a$) in an irregular region with unit area. The known-intensity tables report expected counts $\Lambda(\calW)\approx\{100,200,500\}$. We repeat the simulation experiment $L = 200$ times within each setting. Examples of the simulated point patterns are shown in Figure \ref{fig:simppex}, while the Appendix includes the details of the simulation specification for the NHPP intensity, the LGCP covariance, and its anisotropy transformation.
% TODO: Supply the simulation code and exact design parameters; do not infer them from plots.

We estimate the pcf at lags $\bh\in\calH$, where $\calH$ is the disc inscribed in $S_H=[-0.2,0.2]^2$, represented by a regular grid. Throughout, we use a symmetric radial Epanechnikov kernel:
\begin{equation*}
    k_b\lrnd \bu;\,\bs\rrnd=\frac{2}{\pi \cdot b^2}\lrnd1-\frac{||\bu-\bs||^2}{b^2}\rrnd\cdot \bbI_{[0,\,b]}(||\bu-\bs||).
\end{equation*}
When the true first-order intensity is known, we use the window-based rule-of-thumb bandwidth $b_s=L_{min}/8\approx0.15$, where $L_{min}$ is the length of the shortest side of the rectangular bounding box of $\calW$. This fixed choice allows comparisons across scenarios and expected counts without changing the smoothing scale, although it need not be optimal for every target pcf.

When the first-order intensity is unknown and estimated, we estimate it as $n/|\calW|$ for the HPP and LGCP, while we use standard kernel smoothing as implemented in the R package \texttt{spatstat} for the NHPP using the bandwidth:
\begin{equation*}
    b^{\star}(n) = \sqrt{\frac{15\cdot|\calW|}{\pi\cdot n}}.
\end{equation*}
This strategy is a computationally inexpensive bandwidth choice so that, under the estimated average intensity, the kernel effective radial support contains an expected number of \(15\) points \citep{mack1979multivariate, diggle1985kernel}.
In the NHPP setting with unknown intensity, given that the pcf should capture variations in intensity at smaller scales than the variation in the first-order intensity, we consider the following set of pcf bandwidths:
\begin{equation*}
    \calB_{\hat{\lambda}}=\lcur 1/4\cdot b^{\star}(n), 1/2\cdot b^{\star}(n), 3/4\cdot b^{\star}(n)\rcur.
\end{equation*}

We compare the estimators using the Monte Carlo estimate of the mean integrated squared error (MISE):
\begin{equation*}
    \widehat{\mathrm{MISE}}^{\hat{g}}=\frac{1}{L}\sum_{l=1}^L\text{ISE}^{\hat{g}}_l,\quad \text{ISE}_l=\int_{\calH}\lrnd\hat{g}_l(\bh)-g(\bh)\rrnd^2\,d\bh.
\end{equation*}

\subsection{Poisson Process: true first-order intensity}
\label{subsec:simPP}
\begin{figure}
    \centering
    \includegraphics[width=0.99\linewidth]{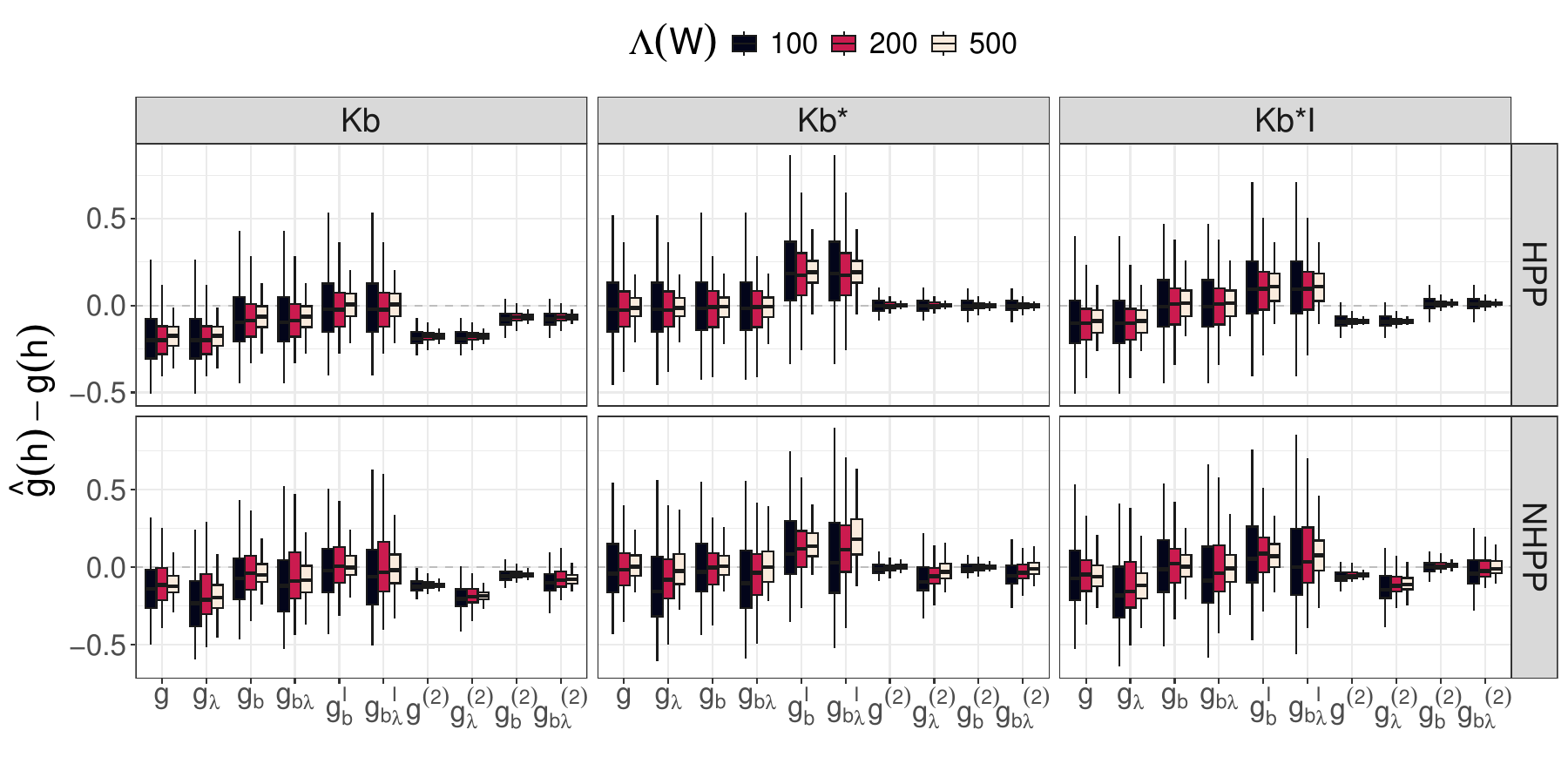}
    \caption{Boxplots of signed estimation errors for the HPP and NHPP for the uncalibrated and calibrated estimators evaluated at $b=0.15$, where the first-order intensity is supposed to be known.}
    \label{fig:ressim1bias}
\end{figure}

%We first compare the reported known-intensity results. 
Figure \ref{fig:ressim1bias} summarizes the distribution of the average estimation errors in the lag-domain over all simulations. It empirically investigates both bias and variance properties of all the estimators under Poisson Process generation assumptions.
For both the HPP and NHPP, target normalization generally brings the externally weighted estimates closer to the true pcf. The internally weighted estimators behave differently: applying either local kernel correction can shift their errors upwards, whereas the uncorrected kernel gives errors more closely centred on zero. Several other uncorrected constructions tend to underestimate the pcf.
Count calibration substantially reduces the dispersion of the spatially averaged errors. In particular, calibrated border-weighted estimators with corrected local kernels are closely centred on the true value. 
Overall, dispersion generally decreases as the expected count increases, in qualitative agreement with the fixed-kernel Poisson variance results.

Table \ref{tab:misepp_HPPtrue} shows the MISE for all the considered estimators in the HPP simulation setting when the true intensity is used. In the HPP case, inverse-intensity weighting gives the same estimates as unweighted aggregation, so the duplicate rows are omitted. All tables report $100\times\widehat{\mathrm{MISE}}$ for ease of comparison.
\begin{table}
    \caption{MISE$\times 10^2$ averaged across replicas for each proposed estimator evaluated at $b=b_s$, for the HPP simulation scenarios with known/true intensity.}
    \label{tab:misepp_HPPtrue}
    \centering
    \begin{adjustbox}{max width=\textwidth}
\begin{tabular}{ll|ccc|ccc|ccc}
    \toprule
     \multicolumn{2}{l|}{\multirow{2}{*}{Estimator}}  & \multicolumn{3}{c|}{$k_b$} & \multicolumn{3}{c|}{$k_b^*$} & \multicolumn{3}{c}{$k_b^{*\ell}$}\\
     \multicolumn{2}{l|}{} & 100 & 200 & 500 & 100 & 200 & 500 & 100 & 200 & 500 \\
     \midrule
         \multirow{3}{*}{Uncalibrated} & $\hat{g}$ & 0.714 & 0.614 & 0.459 & 0.515 & 0.499 & 0.364 & 0.521 & 0.352 & 0.220 \\
         & $\hat{g}_b$ & 0.462 & 0.316 & 0.142 & 0.466 & 0.240 & 0.093 & 0.502 & 0.266 & 0.117 \\ 
         & $\hat{g}_b^I$ & 0.427 & 0.279 & 0.100 & 1.222 & 1.064 & 0.937 & 0.714 & 0.407 & 0.261 \\ 
         \cmidrule{2-11}
         \multirow{2}{*}{Calibrated} & $\hat{g}^{(2)}$ & 0.446 & 0.384 & 0.382 & 0.112 & 0.051 & 0.017 & 0.153 & 0.127 & 0.123 \\ 
         & $\hat{g}^{(2)}_b$           &  0.107 & 0.066 & 0.058 & 0.045 & 0.016 & 0.004 & 0.051 & 0.016 & 0.005 \\ 
         \bottomrule
    \end{tabular}
\end{adjustbox}
\end{table}
The reported MISE decreases as $\Lambda(\calW)$ increases. Among the reported uncalibrated estimators, the border re-weighted global estimator with target-normalized local kernels has the smallest MISE compared to all other uncalibrated estimators when $\Lambda(\calW)=200, 500$. The customary estimators, identified by $\hat{g}_b^I$ with non-normalized local kernel $k_b$, is a close second in the uncalibrated class. Within the calibrated class, target normalization with border weighting gives the smallest reported MISE at every count, with a tie with data-location correction at count $200$ to the reported precision. These calibrated constructions also outperform all uncalibrated alternatives. At expected count $500$, for example, $100\times\widehat{\mathrm{MISE}}$ for the calibrated border-weighted estimator decreases from $0.058$ with the uncorrected kernel to $0.004$ with target normalization.

Table \ref{tab:misepp_NHPPtrue} shows the MISE for the considered estimators in the NHPP simulation setting when the true intensity is used, in which we can also assess the relevance of inverse-intensity weighting.
\begin{table}
    \caption{MISE$\times 10^2$ averaged across the replicas for each proposed estimator evaluated at $b=b_s$, and for the NHPP simulation scenarios with known/true intensity.}
    \label{tab:misepp_NHPPtrue}
    \centering
    \begin{adjustbox}{max width=\textwidth}
\begin{tabular}{ll|ccc|ccc|ccc}
    \toprule
     \multicolumn{2}{l|}{\multirow{2}{*}{Estimator}}  & \multicolumn{3}{c|}{$k_b$} & \multicolumn{3}{c|}{$k_b^*$} & \multicolumn{3}{c}{$k_b^{*\ell}$}\\
     \multicolumn{2}{l|}{} & 100 & 200 & 500 & 100 & 200 & 500 & 100 & 200 & 500 \\
     \midrule
         \multirow{6}{*}{Uncalibrated} & $\hat{g}$ & 0.629 & 0.429 & 0.271 & 0.650 & 0.297 & 0.108 & 0.616 & 0.340 & 0.186 \\
         & $\hat{g}_\lambda$ & 1.456 & 0.973 & 0.568 & 2.283 & 1.261 & 0.896 & 1.601 & 0.890 & 0.526 \\ 
         & $\hat{g}_b$ & 0.502 & 0.284 & 0.105 & 0.586 & 0.269 & 0.097 & 0.631 & 0.314 & 0.131 \\ 
         & $\hat{g}_{b,\lambda}$ & 1.367 & 0.789 & 0.258 & 1.649 & 0.707 & 0.310 & 1.619 & 0.874 & 0.451 \\ 
         & $\hat{g}_b^I$ & 0.500 & 0.287 & 0.098 & 1.096 & 0.610 & 0.467 & 0.788 & 0.446 & 0.223 \\
         & $\hat{g}_{b,\lambda}^I$ & 1.495 & 0.968 & 0.241 & 3.418 & 2.021 & 1.817 & 2.028 & 1.242 & 0.708 \\ 
         \cmidrule{2-11}
         \multirow{4}{*}{Calibrated} & $\hat{g}^{(2)}$ & 0.276 & 0.225 & 0.215 & 0.151 & 0.064 & 0.029 & 0.151 & 0.107 & 0.074 \\
         & $\hat{g}^{(2)}_\lambda$     &  0.730 & 0.559 & 0.438 & 1.023 & 0.644 & 0.565 & 0.606 & 0.340 & 0.223 \\
         & $\hat{g}^{(2)}_b$           & 0.108 & 0.059 & 0.042 & 0.086 & 0.036 & 0.013 & 0.092 & 0.050 & 0.016 \\ 
         & $\hat{g}^{(2)}_{b,\lambda}$ & 0.584 & 0.288 & 0.111 & 0.528 & 0.234 & 0.108 & 0.620 & 0.331 & 0.124 \\ 
         \bottomrule
    \end{tabular}
\end{adjustbox}
\end{table}
The highlighted empirical patterns are the same as for the HPP, with external global border re-weighting and target-normalized local kernels yielding the smallest reported MISE at every count within the uncalibrated and calibrated class. Furthermore, we notice how inverse-intensity weighting increases MISE relative to each corresponding construction without this weighting in all reported NHPP comparisons.

\begin{figure}
    \centering
    \begin{subfigure}[b]{.95\textwidth}
    \centering
        \includegraphics[width=0.95\linewidth]{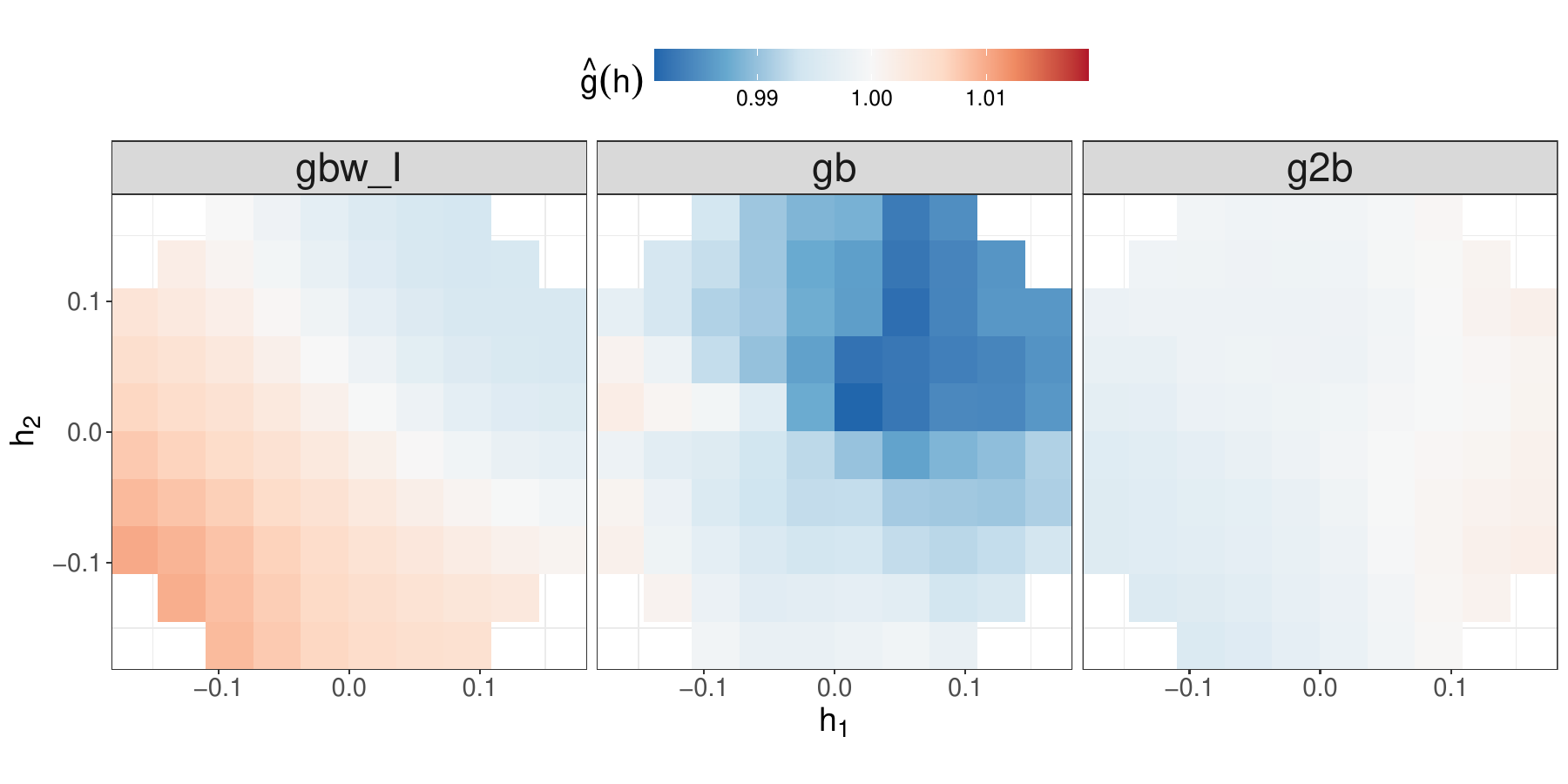}
        \caption{}
        \label{fig:ressimsurfhpp}
    \end{subfigure}
     \begin{subfigure}[b]{.95\textwidth}
    \centering
        \includegraphics[width=0.95\linewidth]{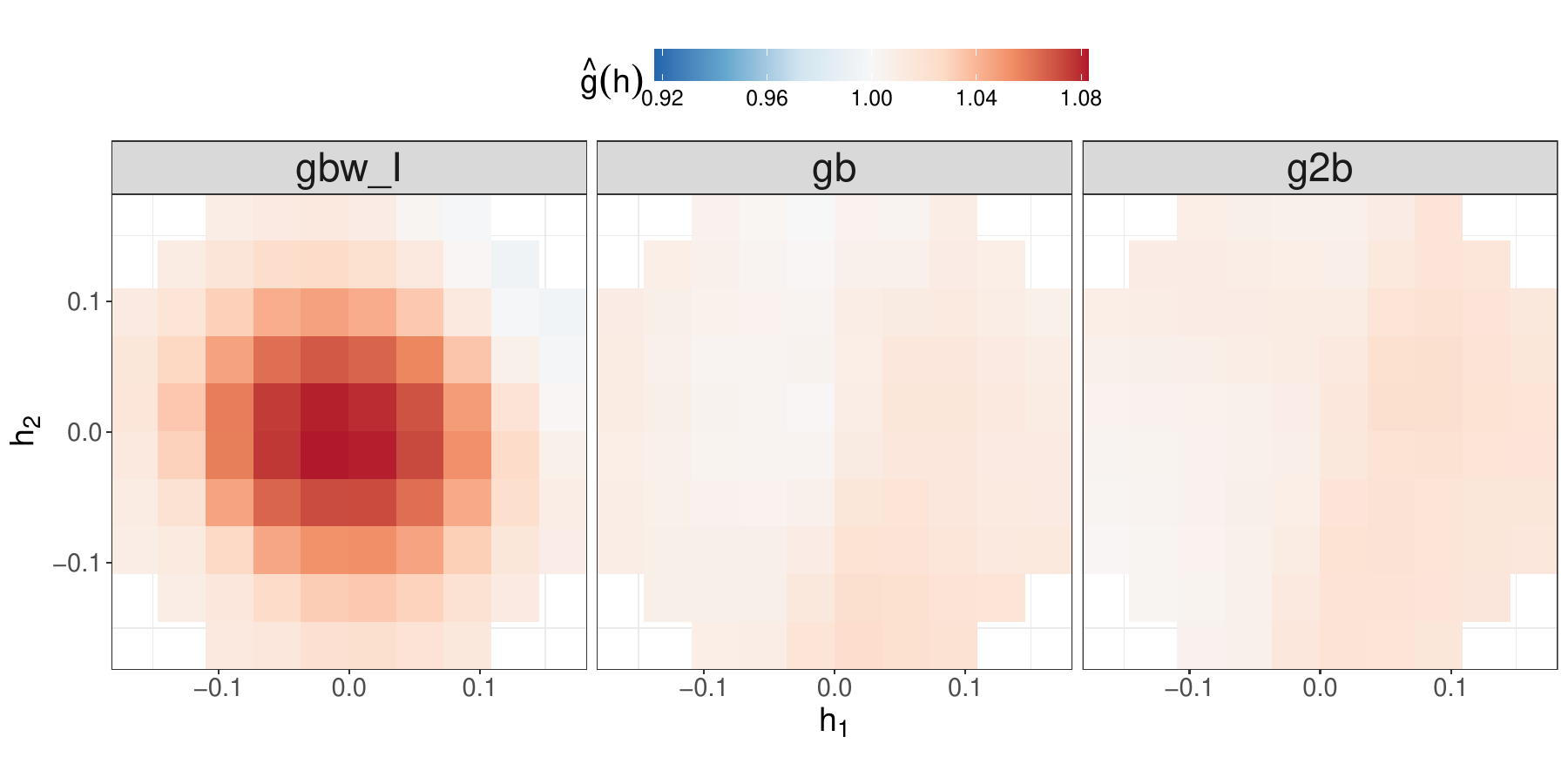}
        \caption{}
        \label{fig:ressimsurfnhpp}
    \end{subfigure}
    \caption{Estimated pcf for the customary and best estimator within each class evaluated at $b = b_s$, for the (a) HPP and (b) NHPP.}
\end{figure}

Overall, the Poisson experiments show substantial MISE reductions from calibration and demonstrate the importance of assessing local kernel correction jointly with aggregation. Figures~\ref{fig:ressimsurfhpp} and~\ref{fig:ressimsurfnhpp} display replicate-averaged pcf surfaces for selected border-weighted estimators at $\Lambda(\calW)=500$, together with the customary estimator $\hat g^I_{b,\lambda}$ using the uncorrected kernel.
Recall that under the Poisson Process, the intensity is constant and the true pcf $g(\bh)= 1,\forall \bh$. It is evident that the calibrated estimator $g^ {(2)}_b$ attains the best performance overall in both cases, providing a pcf estimate very close to the true one almost everywhere across the lag domain $\calH$. Nevertheless, differences are more evident in the NHPP scenario, where $g_{b, \lambda}^I$ uniformly overestimates the true pcf, while its competitors provide comparable performance.

\subsection{Poisson Process: estimated first-order intensity}
\label{subsec:simPP_lambdaest}

We next examine performance when the first-order intensity is estimated from the observed pattern. We retain the customary estimator $\hat g^I_{b,\lambda}$ and the externally border-weighted constructions $\hat g_b$ and $\hat g_b^{(2)}$, which performed well in the preceding Poisson experiments. For the HPP, $\hat g^I_{b,\lambda}=\hat g_b^I$ because the fitted intensity is constant. Table~\ref{tab:misehpp_est} reports the results.
\begin{table}
    \caption{MISE$\times 10^2$ averaged across the replicas for the best proposed estimator within each class evaluated at $b=b_s$ for the HPP generation mechanism.}
    \label{tab:misehpp_est}
    \centering
    \begin{adjustbox}{max width=\textwidth}
\begin{tabular}{ll|ccc|ccc|ccc}
    \toprule
    \multicolumn{2}{l|}{\multirow{2}{*}{Estimator}}  &  \multicolumn{3}{c|}{$k_b$} & \multicolumn{3}{c|}{$k_b^*$} & \multicolumn{3}{c}{$k_b^{*\ell}$}\\
    \multicolumn{2}{l|}{}  & $100$ & $200$ & $500$ & $100$ & $200$ & $500$ & $100$ & $200$ & $500$ \\
    \midrule
    $\hat{g}_{b}^I$ & $b_s$                   & 0.052 & 0.024 & 0.008 & 0.585 & 0.539 & 0.518 & 0.170 & 0.133 & 0.126\\
    $\hat{g}_b$  & $b_s$                   & 0.149 & 0.084 & 0.066 & 0.062 & 0.026 & 0.008 & 0.068 & 0.021 & 0.009\\
    $\hat{g}^{(2)}_b$   & $b_s$                    & 0.107 & 0.066 & 0.058 & 0.045 & 0.016 & 0.004 & 0.052 & 0.016 & 0.005\\
    \bottomrule
    \end{tabular}
\end{adjustbox}
\end{table}
The main message of the empirical results is not sensibly different from that of the previous section. The calibrated border-weighted estimator with a corrected local kernel again gives the smallest reported MISE. Target normalization and local correction perform similarly for this construction. With the uncorrected kernel, the customary estimator outperforms the two externally weighted alternatives. However, when either local correction is applied to the internally weighted estimator, its MISE is substantially larger than that of the corresponding externally weighted estimators. Thus, local correction is beneficial in combination with external border weighting and calibration, but not uniformly across aggregation strategies.
The improvement over the customary estimator is smaller than in the known-intensity HPP experiment. For example, at expected count $500$, $100\times\widehat{\mathrm{MISE}}$ decreases from $0.008$ for the customary estimator to $0.004$ for the target-normalized calibrated border estimator. This is probably due to the fact that the homogeneous intensity from the count already removes much of the count-related variability present in the known-intensity comparison.

We also check the estimators' performance under an NHPP generation mechanism. The results for all bandwidths in $\calB_{\hat{\lambda}}$ are reported in Table \ref{tab:misenhpp_est}, so that the best compromise in relation to the first-order intensity bandwidth can be identified.
\begin{table}
    \caption{MISE$\times 10^2$ averaged across the replicas for the best proposed estimator within each class evaluated at $\calB_{\hat{\lambda}}^k, k=1,2,3$ for the NHPP generation mechanism.}
    \label{tab:misenhpp_est}
    \centering
    \begin{adjustbox}{max width=\textwidth}
\begin{tabular}{ll|ccc|ccc|ccc}
    \toprule
    \multicolumn{2}{l|}{\multirow{2}{*}{Estimator}}  & \multicolumn{3}{c|}{$k_b$} & \multicolumn{3}{c|}{$k_b^*$} & \multicolumn{3}{c}{$k_b^{*\ell}$}\\
    \multicolumn{2}{l|}{}  & $100$ & $200$ & $500$ & $100$ & $200$ & $500$  & $100$ & $200$ & $500$ \\
    \midrule
    \multirow{3}{*}{$\hat{g}_{b,\lambda}^I$}  & $\calB_{\hat{\lambda}}^1$  & 1.313 & 1.252 & 0.977              & 1.220 & 1.166 & 0.903 & 1.286 & 1.212 & 0.926 \\
                                  & $\calB_{\hat{\lambda}}^2$  & 1.238 & 1.191 & 0.937              & 0.972 & 0.976 & 0.828 & 1.107 & 1.092 & 0.854 \\
                                  & $\calB_{\hat{\lambda}}^3$  & 1.218 & 1.173 & 0.929              & 0.846 & 0.892 & 0.662 & 0.973 & 1.002 & 0.807 \\
     \cmidrule{2-11}
    \multirow{3}{*}{$\hat{g}_b$}  & $\calB_{\hat{\lambda}}^1$  & 0.195 & 0.148 & 0.097                & 0.184 & 0.136 & 0.087 & 0.184 & 0.136 & 0.088 \\
                                  & $\calB_{\hat{\lambda}}^2$  & 0.145 & 0.124 & 0.086                & 0.099 & 0.094 & 0.068 & 0.097 & 0.091 & 0.067 \\
                                  & $\calB_{\hat{\lambda}}^3$  & 0.198 & 0.149 & 0.096                & 0.099 & 0.092 & 0.067 & 0.091 & 0.087 & 0.065 \\
     \cmidrule{2-11}
    \multirow{3}{*}{$\hat{g}^{(2)}_b$}   & $\calB_{\hat{\lambda}}^1$   & 0.159 & 0.126 & 0.092             & 0.156 & 0.117 & 0.083& 0.158 & 0.116 & 0.084 \\
                                         & $\calB_{\hat{\lambda}}^2$   & 0.087 & 0.098 & 0.081             & 0.062 & 0.073 & 0.064 & 0.061 & 0.069 & 0.063 \\
                                         & $\calB_{\hat{\lambda}}^3$   & 0.121 & 0.119 & 0.091             & 0.053 & 0.070 & 0.063 & 0.049 & 0.064 & 0.061 \\
    \bottomrule
    \end{tabular}
\end{adjustbox}
\end{table}
For the corrected kernels, the larger pcf bandwidths generally give smaller MISE within the tested range. This is consistent with the constant target $g=1$ and the associated reduction in smoothing variability, although the displayed values do not decrease strictly in every comparison. With the uncorrected kernel, the external border-weighted estimators perform best at the intermediate bandwidth, and their MISE increases at the largest bandwidth. The externally border-weighted constructions substantially outperform the internally border-intensity-weighted construction in this NHPP experiment. The smallest reported MISE at every count is attained by the calibrated border-weighted estimator with local-correction and the largest tested bandwidth. These results support the use of corrected border-weighted constructions under the chosen plug-in intensity fit.

\subsection{Log-Gaussian Cox Process}
\label{subsec:simlgcp}
The preceding Poisson experiments correspond to the setting in which the variance and calibration results are derived. We now examine performance under a clustered log-Gaussian Cox process with homogeneous marginal first-order intensity. As in the HPP, inverse-intensity weighting then coincides with the corresponding construction without this weighting, so duplicate rows are omitted.
We consider both an isotropic LGCP and a geometrically anisotropic LGCP$_a$, whose nonconstant pcfs must be recovered in both magnitude and shape. 
The LGCP experiments provide a useful robustness check because the conditional calibration developed under the Poisson assumption is no longer exact. 

\begin{figure}
    \centering
    \includegraphics[width=0.95\linewidth]{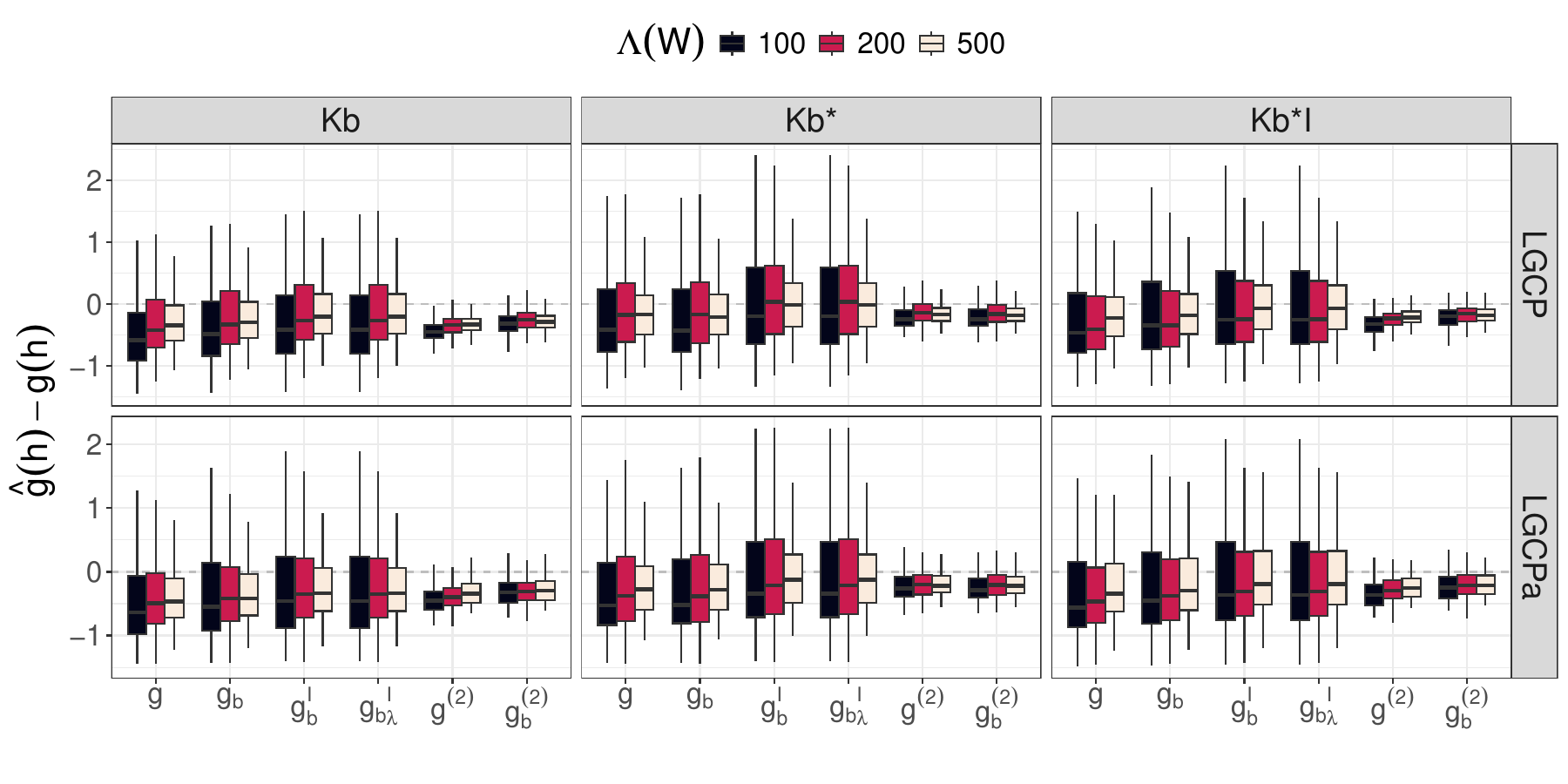}
    \caption{Boxplots of signed estimation errors for the isotropic and anisotropic LGCP in the considered window, with known first-order intensity.}
    \label{fig:ressim2bias}
\end{figure}

Figure~\ref{fig:ressim2bias} summarizes the average error in the whole lag domain across all simulation studies, showing residual discrepancies from the nonconstant target.
We notice how all estimators exhibit a general pattern of underestimation. Smoothing a nonconstant target with the fixed rule-of-thumb bandwidth can contribute to this attenuation, especially under a non-optimal choice of the bandwidth as given by the thumb rule discussed at the beginning of Section \ref{sec:simstudy}. However, as in the Poisson Process settings, the calibrated estimates appear to have comparable errors but sensibly smaller dispersion in all displayed experiments. We can observe that, empirically, both bias and variance tend to decrease as the expected counts increase, even though a systematic discrepancy from the target remains.

Tables~\ref{tab:misepp_LGCPtrue} and \ref{tab:misepp_LGCPatrue} report the known-intensity MISE for the isotropic and anisotropic cases.
\begin{table}
    \caption{MISE$\times 10^2$ averaged across the replicas for each proposed estimator evaluated at $b=b_s$, and for the isotropic LGCP simulation scenarios with known/true intensity.}
    \label{tab:misepp_LGCPtrue}
    \centering
    \begin{adjustbox}{max width=\textwidth}
\begin{tabular}{ll|ccc|ccc|ccc}
    \toprule
     \multicolumn{2}{l|}{\multirow{2}{*}{Estimator}}  & \multicolumn{3}{c|}{$k_b$} & \multicolumn{3}{c|}{$k_b^*$} & \multicolumn{3}{c}{$k_b^{*\ell}$}\\
     \multicolumn{2}{l|}{} & 100 & 200 & 500 & 100 & 200 & 500 & 100 & 200 & 500 \\
     \midrule
         \multirow{3}{*}{Uncalibrated} & $\hat{g}$ & 8.721 & 7.524 & 3.795 & 9.229 & 8.320 & 3.025 & 8.261 & 7.004 & 3.328 \\ 
         & $\hat{g}_b$ & 9.558 & 8.682 & 3.910 & 9.994 & 9.067 & 3.073 & 9.793 & 7.600 & 3.541 \\
         & $\hat{g}_b^I$ & 10.045 & 9.347 & 3.989 & 12.801 & 11.636 & 3.571 & 11.331 & 8.638 & 3.901 \\
         \cmidrule{2-11}
         \multirow{2}{*}{Calibrated} & $\hat{g}^{(2)}$ & 2.542 & 1.621 & 1.457 & 1.323 & 0.935 & 0.656 & 1.633 & 1.083 & 0.709 \\ 
         & $\hat{g}^{(2)}_b$           &  1.558 & 1.108 & 1.165 & 1.131 & 0.893 & 0.623 & 1.028 & 0.798 & 0.569 \\  
         \bottomrule
    \end{tabular}
\end{adjustbox}
\end{table}
\begin{table}
    \caption{MISE$\times 10^2$ obtained by averaging across the replicas for each proposed estimator evaluated at $b=b_s$, and for the anisotropic LGCP$_a$ simulation scenarios with known/true intensity.}
    \label{tab:misepp_LGCPatrue}
    \centering
    \begin{adjustbox}{max width=\textwidth}
\begin{tabular}{ll|ccc|ccc|ccc}
    \toprule
     \multicolumn{2}{l|}{\multirow{2}{*}{Estimator}}  & \multicolumn{3}{c|}{$k_b$} & \multicolumn{3}{c|}{$k_b^*$} & \multicolumn{3}{c}{$k_b^{*\ell}$}\\
     \multicolumn{2}{l|}{} & 100 & 200 & 500 & 100 & 200 & 500 & 100 & 200 & 500 \\
     \midrule
         \multirow{3}{*}{Uncalibrated} & $\hat{g}$ & 9.949 & 6.989 & 4.340 & 9.756 & 7.359 & 4.534 & 10.043 & 8.199 & 4.873 \\ 
         & $\hat{g}_b$ & 11.095 & 7.465 & 4.475 & 9.466 & 7.542 & 4.721 & 11.823 & 8.947 & 5.117 \\
         & $\hat{g}_b^I$ & 11.892 & 7.824 & 4.348 & 12.946 & 9.103 & 5.230 & 13.333 & 9.876 & 5.531 \\ 
         \cmidrule{2-11}
         \multirow{2}{*}{Calibrated} & $\hat{g}^{(2)}$ & 2.796 & 2.131 & 1.672 & 1.519 & 0.999 & 0.791 & 1.955 & 1.322 & 0.983 \\ 
         & $\hat{g}^{(2)}_b$           &  1.726 & 1.504 & 1.364 & 1.233 & 0.902 & 0.772 & 1.234 & 0.926 & 0.799 \\ 
         \bottomrule
    \end{tabular}
\end{adjustbox}
\end{table}
The unweighted uncalibrated estimator has the smallest MISE within most kernel specifications. The exception is the target-normalized anisotropic LGCP at expected count $100$, for which external border weighting performs better. For the isotropic LGCP, data-correction on the local kernels gives the smallest uncalibrated MISE at counts $100$ and $200$, while target normalization performs best at count $500$. For the anisotropic LGCP, the best uncalibrated kernel choice varies with the count, and the uncorrected unweighted estimator performs best at counts $200$ and $500$. These differences reflect the overall bias-variance balance rather than a uniform advantage of one local correction, and could be improved by considering a tailored choice for the bandwidth.
Both local corrections reduce MISE relative to the uncorrected kernel for every calibrated construction reported in these tables. Among the calibrated estimators, border weighting with data-location correction gives the smallest MISE at every count for the isotropic LGCP, whereas border weighting with target normalization performs best at every count for the anisotropic LGCP. The latter two corrections are nearly tied at count $100$.

\begin{figure}
    \centering
    \begin{subfigure}[b]{.35\textwidth}
        \includegraphics[width=0.99\linewidth]{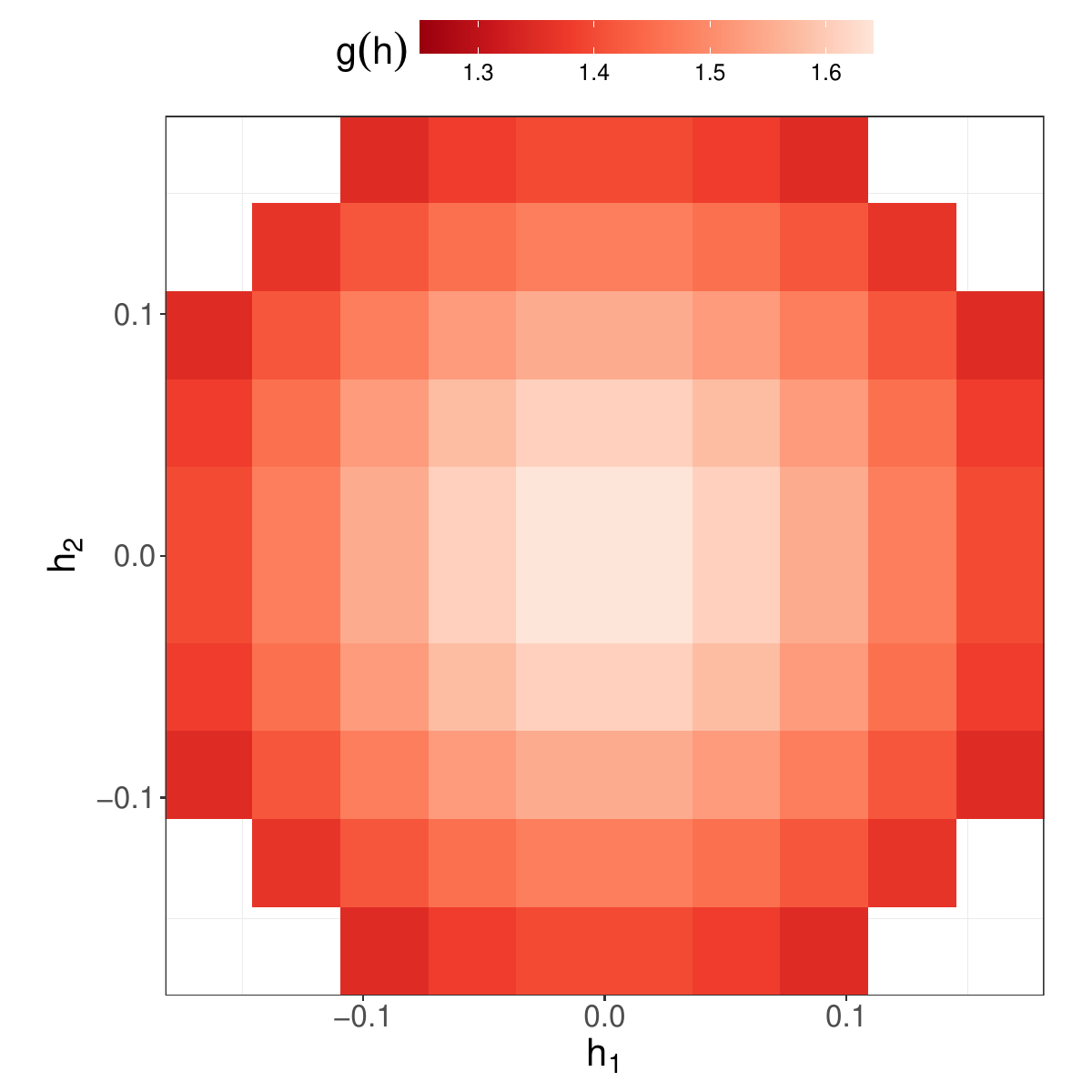}
        \caption{}
        \label{fig:estimated_lgcp_true}
    \end{subfigure}
    \begin{subfigure}[b]{.64\textwidth}
        \includegraphics[width=0.99\linewidth,trim={0cm 3cm 0cm 3cm},clip]{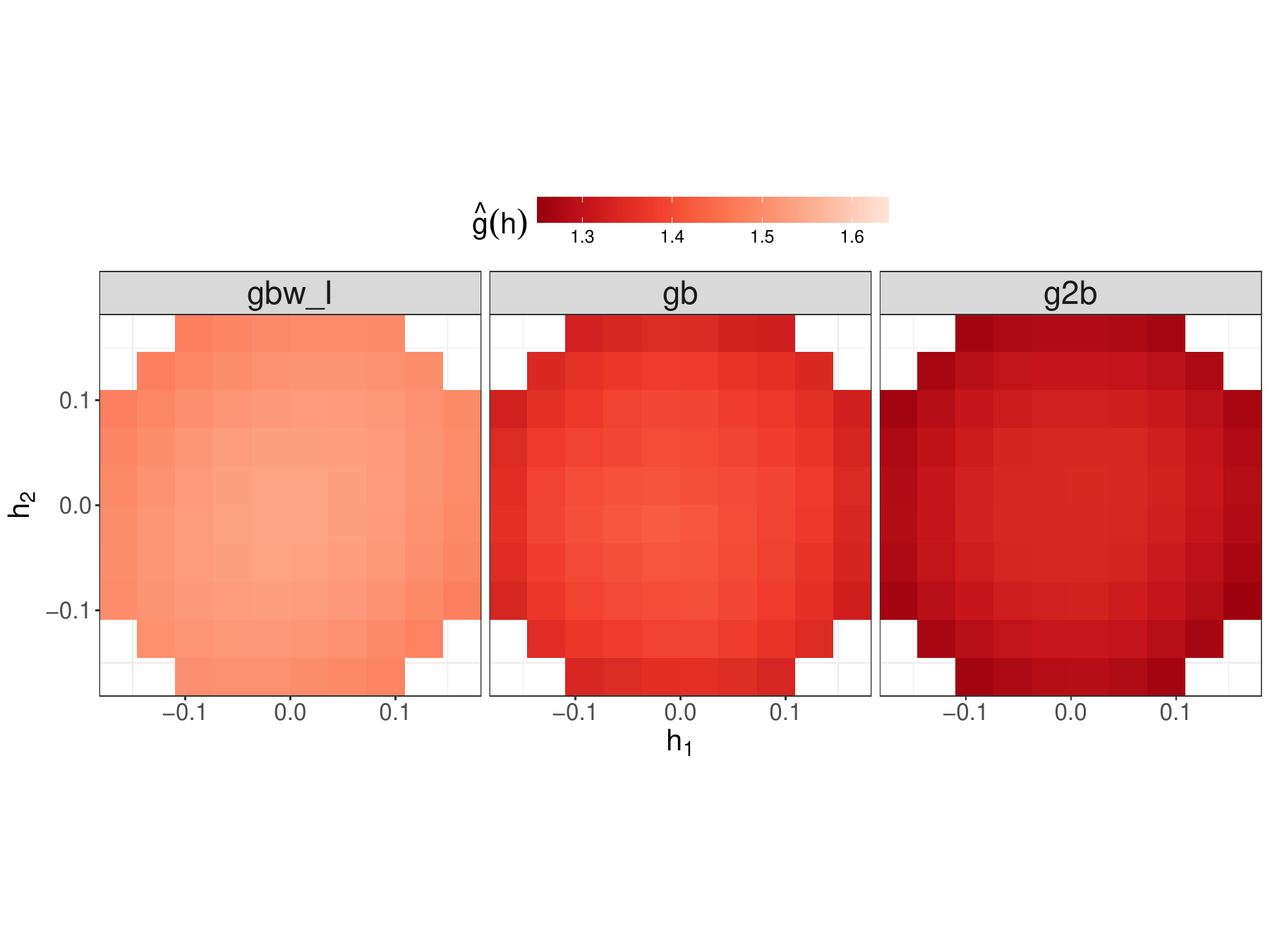}
        \caption{}
        \label{fig:estimated_lgcp_estimate}
    \end{subfigure}
     \begin{subfigure}[b]{.35\textwidth}
        \includegraphics[width=0.99\linewidth]{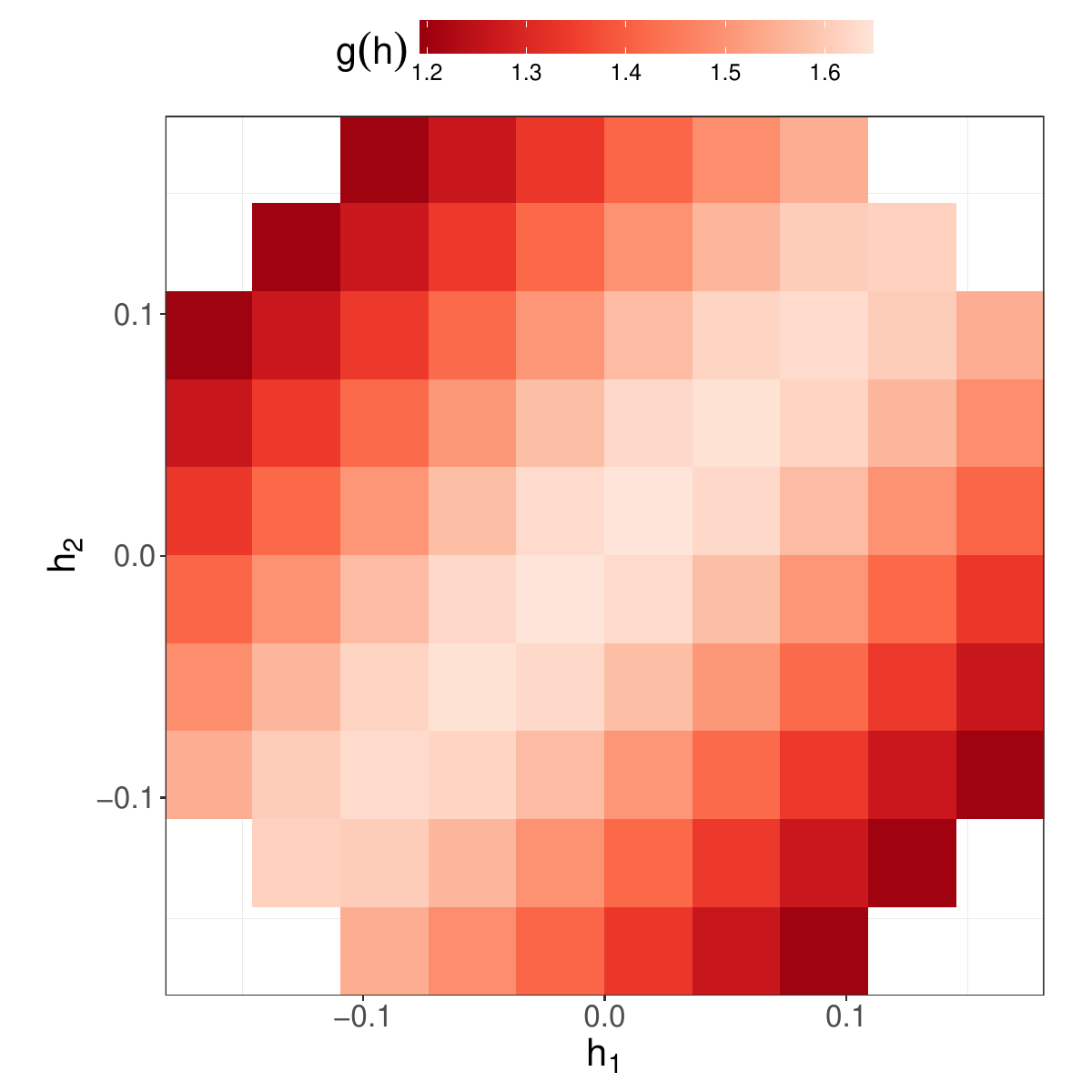}
        \caption{}
        \label{fig:estimated_lgcpa_true}
    \end{subfigure}
    \begin{subfigure}[b]{.64\textwidth}
        \includegraphics[width=0.99\linewidth,trim={0cm 3cm 0cm 3cm},clip]{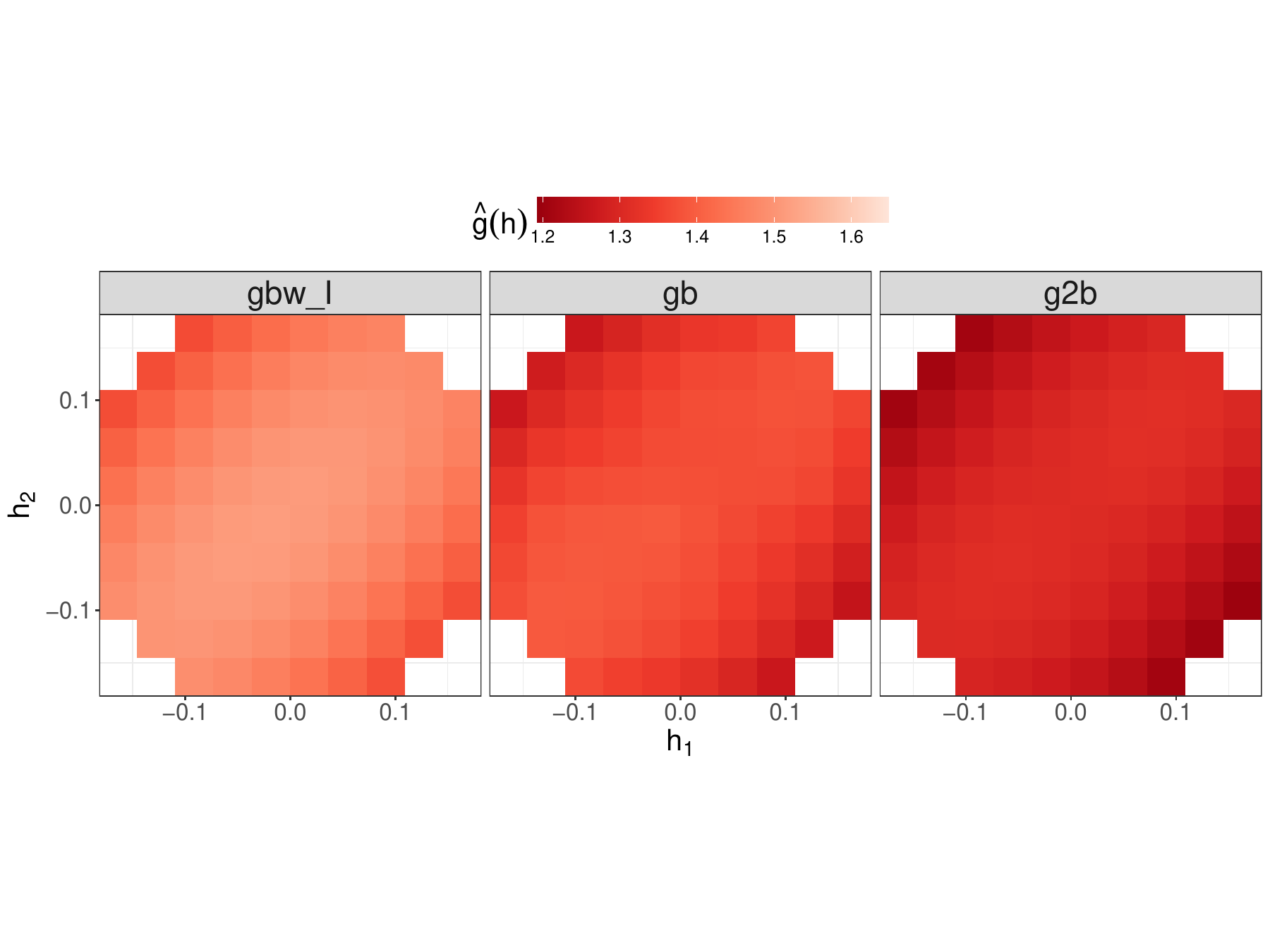}
        \caption{}
        \label{fig:estimated_lgcpa}
    \end{subfigure}
    \caption{True (left panels) and estimated (right panels) pcf obtained by averaging across the replicas by type of estimator and domain for isotropic (top panels) and anisotropic (bottom panels) LGCP simulated scenario.}
    \label{fig:estimated_lgcp}
\end{figure}

Figure~\ref{fig:estimated_lgcp} compares the true pcf with replicate-averaged surfaces from selected border-weighted constructions and the customary estimator in both settings.
The displayed estimates retain some radial and directional features, but their magnitude is attenuated relative to the truth. In particular, the calibrated surface is flatter and lower than the true pcf. Its lower MISE should therefore be interpreted together with the reduction in dispersion shown in Figure~\ref{fig:ressim2bias}, rather than as evidence of uniformly improved recovery of the clustering amplitude.

Following the results for known first-order intensity, we also verify the performance when the 1-st order intensity is estimated from the data as $\hat{\lambda}=\frac{n}{|\calW|}$. Table \ref{tab:miselgcp_est} collects the results for both the isotropic and anisotropic LGCP.
\begin{table}
    \caption{MISE$\times 10^2$ obtained by averaging across the replicas for the best proposed estimator within each class evaluated at $b=b_s$ for the LGCP and LGCP$_a$ generation mechanism.}
    \label{tab:miselgcp_est}
    \centering
    \begin{adjustbox}{max width=\textwidth}
\begin{tabular}{lll|ccc|ccc|ccc}
    \toprule
    \multicolumn{3}{l|}{\multirow{2}{*}{Estimator}}  & \multicolumn{3}{c|}{$k_b$} & \multicolumn{3}{c|}{$k_b^*$} & \multicolumn{3}{c}{$k_b^{*\ell}$}\\
    \multicolumn{3}{l|}{}  & $100$ & $200$ & $500$ & $100$ & $200$ & $500$  & $100$ & $200$ & $500$ \\
    \midrule
    \multirow{3}{*}{LGCP} & $\hat{g}_{b}^I$ & $b_s$                   & 2.691 & 1.664 & 1.474 & 1.374 & 0.946 & 0.665 & 1.748 & 1.118 & 0.721 \\
     &$\hat{g}_b$  & $b_s$                   & 1.735 & 1.215 & 1.182 & 1.244 & 0.948 & 0.630 & 1.167 & 0.851 & 0.585 \\
    & $\hat{g}^{(2)}_b$   & $b_s$                    & 1.558 & 1.108 & 1.165 & 1.131 & 0.893 & 0.623 & 1.028 & 0.798 & 0.569 \\
    \cmidrule{2-12}
    \multirow{3}{*}{LGCP$_a$} & $\hat{g}_{b}^I$ & $b_s$                   & 2.955 & 2.183 & 1.691 & 1.584 & 1.027 & 0.802 & 2.086 & 1.363 & 0.998 \\
     & $\hat{g}_b$  & $b_s$                   & 1.889 & 1.523 & 1.354 & 1.346 & 0.929 & 0.779 & 1.293 & 0.943 & 0.795 \\
    & $\hat{g}^{(2)}_b$   & $b_s$                    & 1.726 & 1.504 & 1.364 & 1.233 & 0.902 & 0.772 & 1.201 & 0.926 & 0.794 \\
    \bottomrule
    \end{tabular}
\end{adjustbox}
\end{table}
For the isotropic LGCP, the calibrated border-weighted estimator with data-location correction has the smallest reported MISE at every count. For the anisotropic LGCP, this correction performs best at count $100$, whereas target normalization performs best at counts $200$ and $500$. The corresponding uncalibrated external border-weighted estimates are close competitors, especially at count $500$. Calibration does not improve every individual comparison: for example, at count $500$ in the anisotropic case with the uncorrected kernel, its MISE is slightly larger than that of the uncalibrated external border estimator. Overall, however, corrected calibrated border-weighted constructions achieve the smallest reported MISE in both LGCP scenarios.

\section{Real data}
\label{sec:realdata}

To illustrate the proposed methodology, we apply selected candidate estimators to two benchmark datasets: \texttt{redwoodfull} \citep{strauss1975model} and the \textit{shelling} data \citep{baddeley2025improved}.
For both datasets, we estimate the pair correlation function using the proposed estimators under two different assumptions on the first-order intensity: (i) a homogeneous intensity function and (ii) a non-homogeneous intensity function.
Note that in practical applications, both the true first-order intensity and pcf are always unknown, and they both need to be estimated. When a homogeneous first-order structure is assumed, then $\hat{\lambda}=n/|\calW|$ and we estimate the pcf using the rule-of-thumb bandwidth $b^{\star}(n-1)$. When instead nonhomogeneity is assumed for the first-order intensity, we consider the same estimation procedure introduced in Section \ref{sec:simstudy} for the plug-in NHPP design (see Section \ref{subsec:simPP_lambdaest}).%, i.e., the first-order intensity is estimated with bandwidth $b^{\star}(n)$ and the pcf using all bandwidths in $\calB_{\hat\lambda}$.

\subsection{Redwood data}
\begin{figure}
    \centering
      \centering
          \begin{subfigure}[b]{.48\textwidth}
            \centering
            \includegraphics[width=0.99\linewidth]{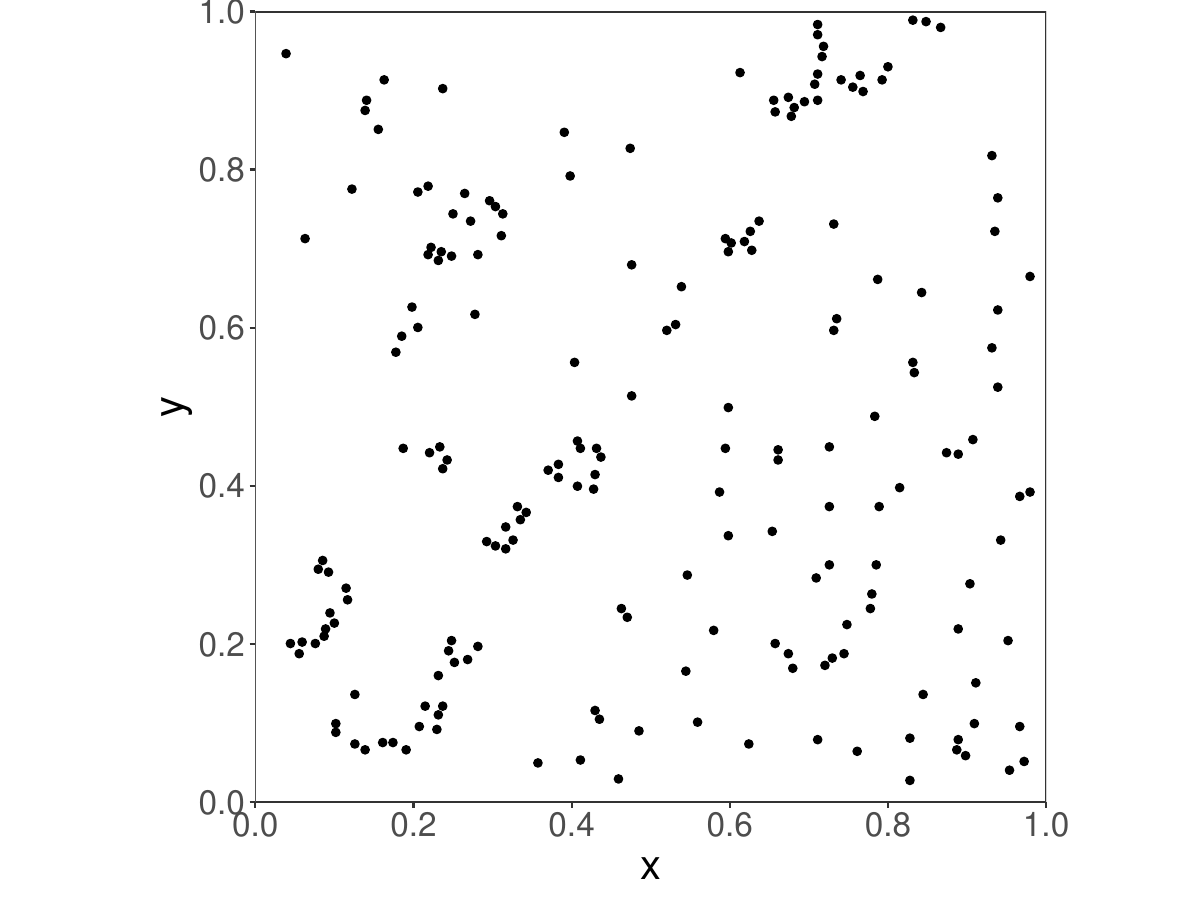}
        \caption{}
        \end{subfigure}
        \begin{subfigure}[b]{.48\textwidth}
         \centering
        \includegraphics[width=0.99\linewidth]{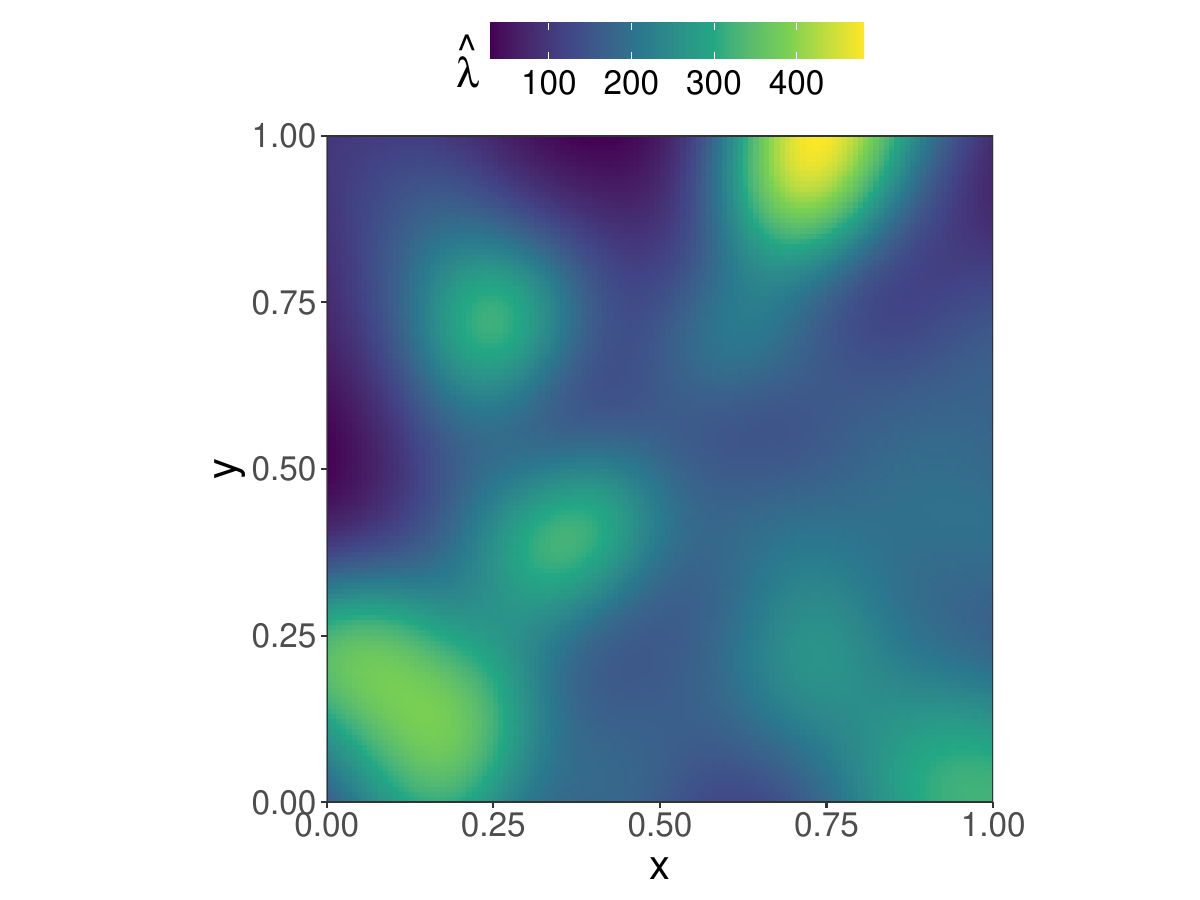}
        \caption{}
    \end{subfigure}
    \caption{(a) Observed point pattern for the \texttt{redwoodfull} and (b) corresponding estimated first-order intensity.}
\label{fig:realdata_1}

    \end{figure}

The \texttt{redwoodfull} dataset gives the positions of 195 seedlings and saplings of California Giant Redwood (\textit{Sequoiadendron giganteum}) in a square sampling region, with an original side length of approximately 130 feet ($39m$), rescaled to the unit square \citep{strauss1975model}. The observed point pattern and estimated first-order intensity are reported in Figure \ref{fig:realdata_1}.

The rescaled window has the same area as the simulation window, although its geometry differs. We use the same lag domain $\calH$ to estimate the anisotropic pcf. The plotted lag coordinates are in rescaled units, and approximate physical distances are obtained by multiplying their lengths by $39\,\mathrm{m}$.
\begin{figure}
    \centering
    \begin{subfigure}[b]{.45\textwidth}
        \includegraphics[width=.95\textwidth,trim={5cm 0 5cm 0},clip]{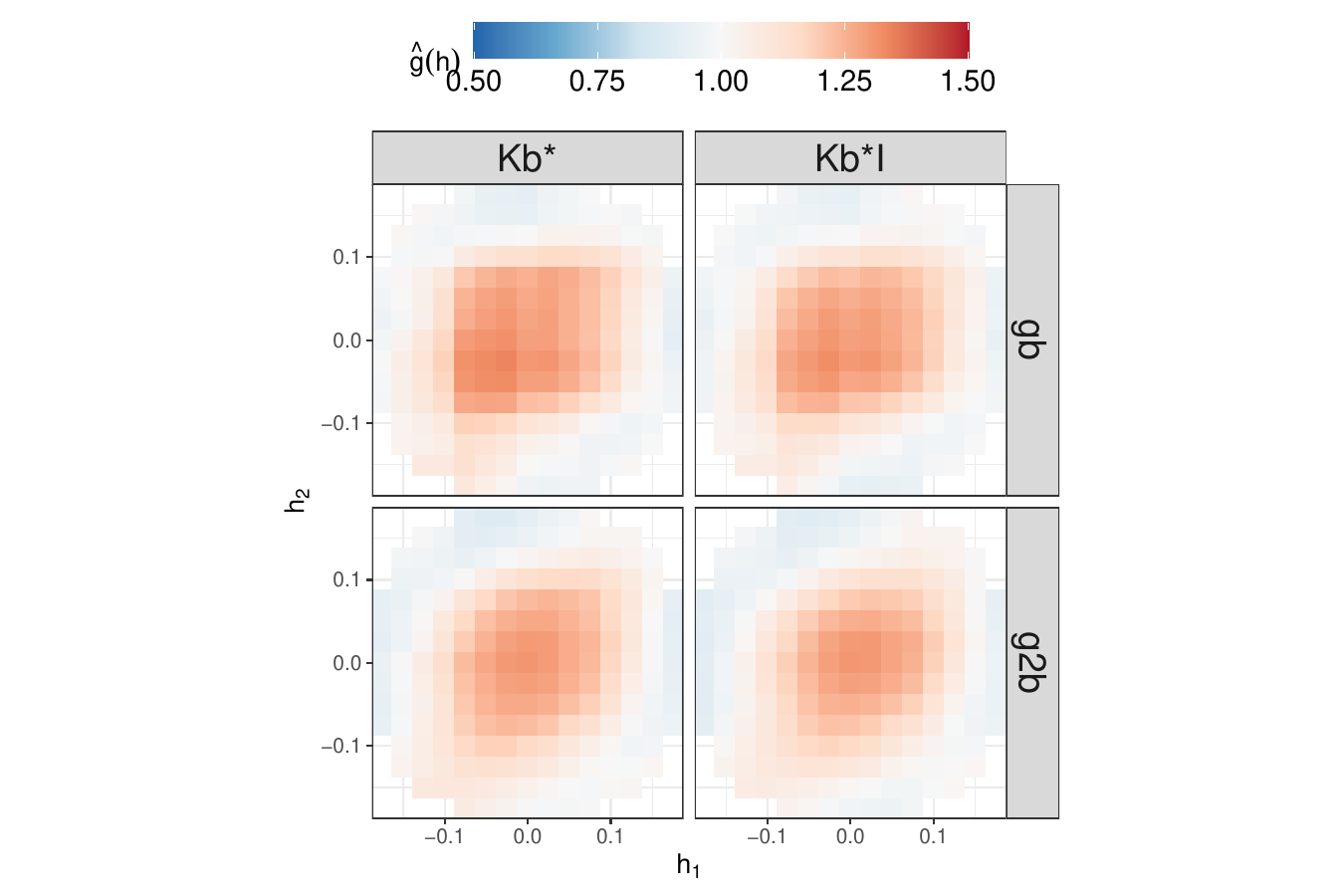}
        \caption{}
    \end{subfigure}
    \begin{subfigure}[b]{.45\textwidth}
        \includegraphics[width=.95\textwidth,trim={5cm 0 5cm 0},clip]{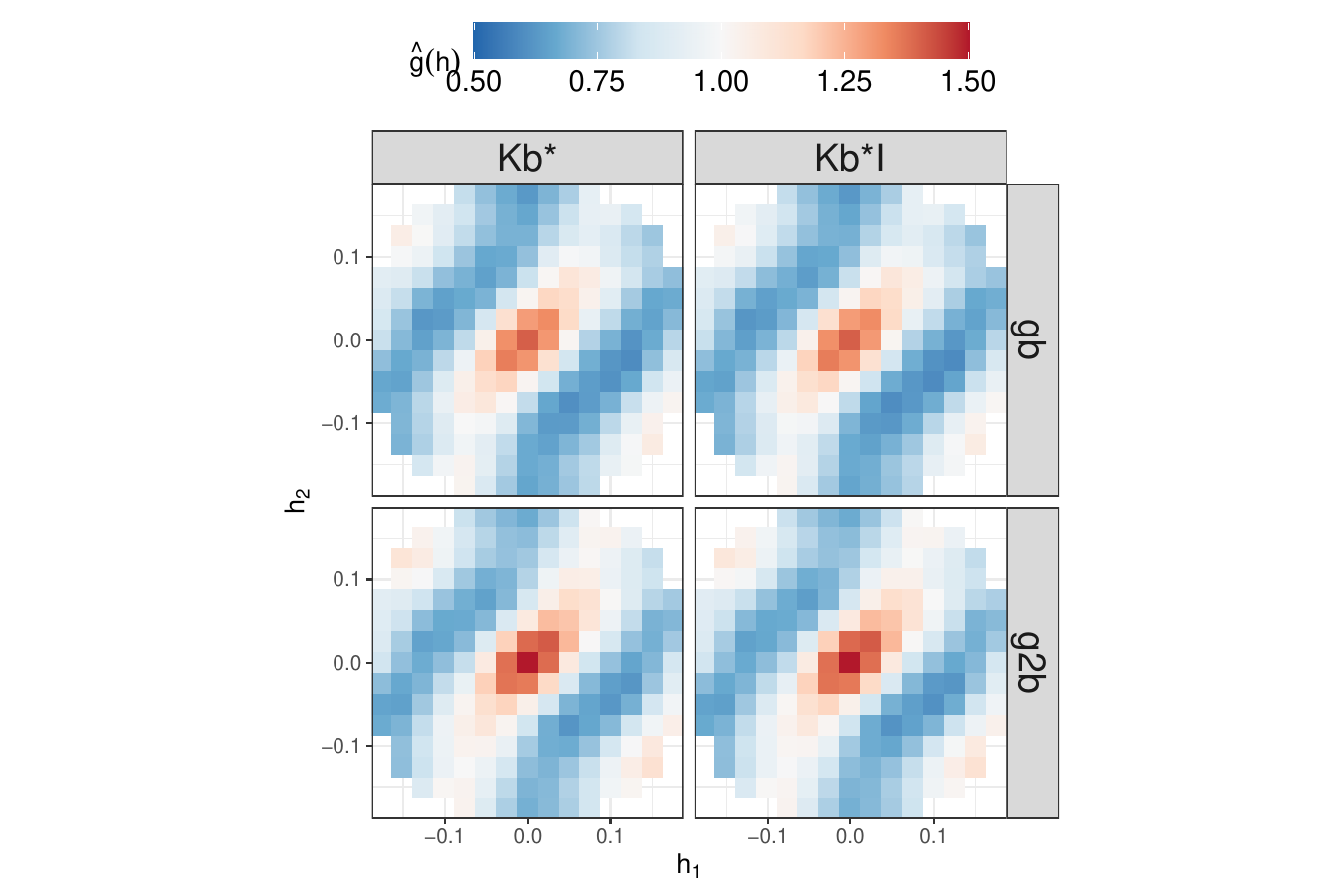}
        \caption{}
    \end{subfigure}
  \caption{Estimated pcf with (a) homogeneous and (b) inhomogeneous first-order intensity for the redwood data.}
   \label{fig:res_redwood}
\end{figure}
Under homogeneous first-order intensity, the estimated pcf is elevated at short displacements, suggesting clustering. The elevation weakens over distances of roughly $4\,\mathrm{m}$ in several directions and appears to extend further along the southwest--northeast axis, towards the edge of the displayed lag domain (approximately $8\,\mathrm{m}$). The figure therefore suggests directional differences, but does not establish the distance at which clustering disappears along that axis.
The same anisotropic behavior is captured under a non-homogeneous first-order intensity fit. However, the extent of residual clustering after accounting for the first-order structure has a shorter range ($\approx 1m$ along the NW-SE line and $\approx 2m$ along the SW-NE one) but is more peaked at short distances, while some values below one are clearly visible at intermediate displacements. These are compatible with residual inhibition, but can also arise when the fitted first-order intensity absorbs part of the clustering. We therefore interpret them cautiously as features conditional on the selected intensity smoother. The short-range clustering is qualitatively consistent with the behaviour described by \citet{strauss1975model}.

\subsection{Shelling data}

\begin{figure}
    \centering
      \centering
          \begin{subfigure}[b]{.48\textwidth}
            \centering
            \includegraphics[width=0.99\linewidth]{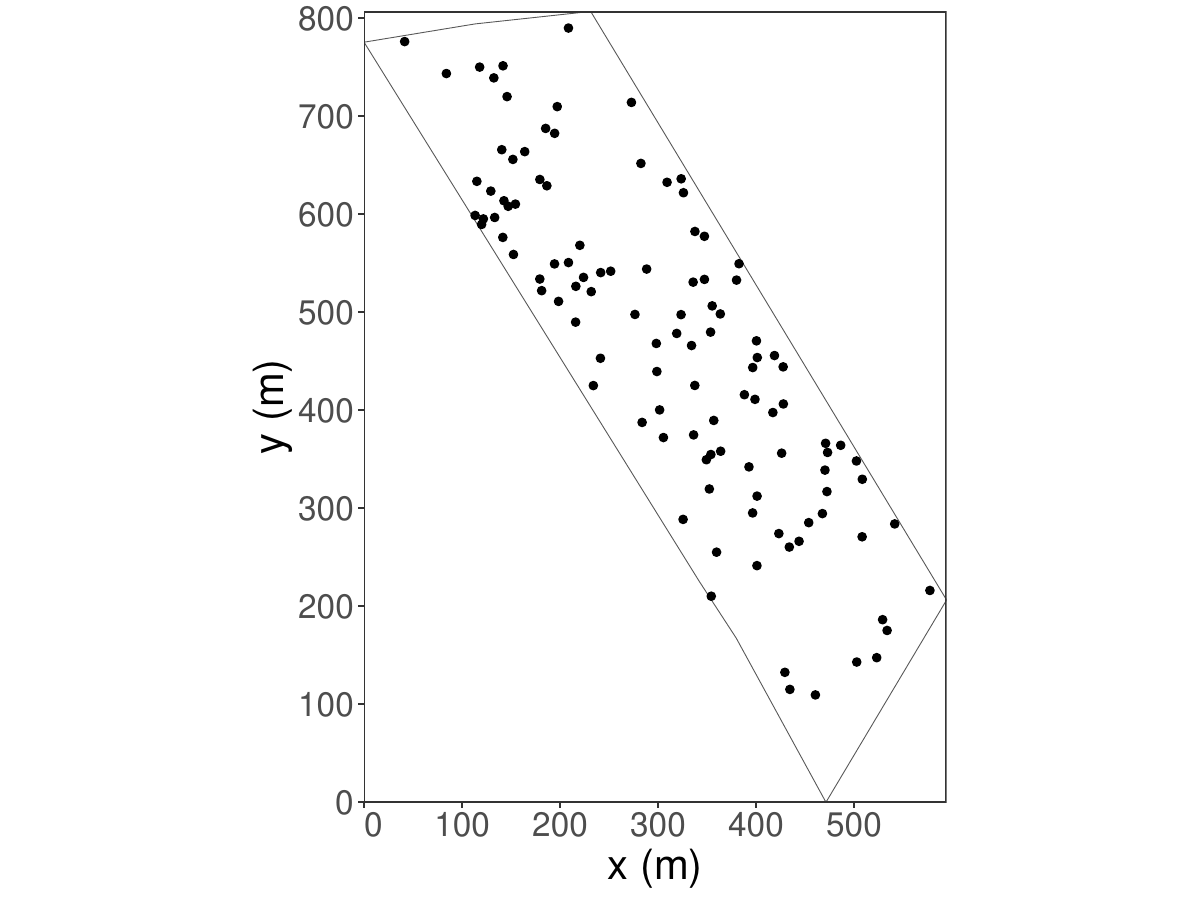}
        \caption{}
        \end{subfigure}
        \begin{subfigure}[b]{.48\textwidth}
         \centering
        \includegraphics[width=0.99\linewidth]{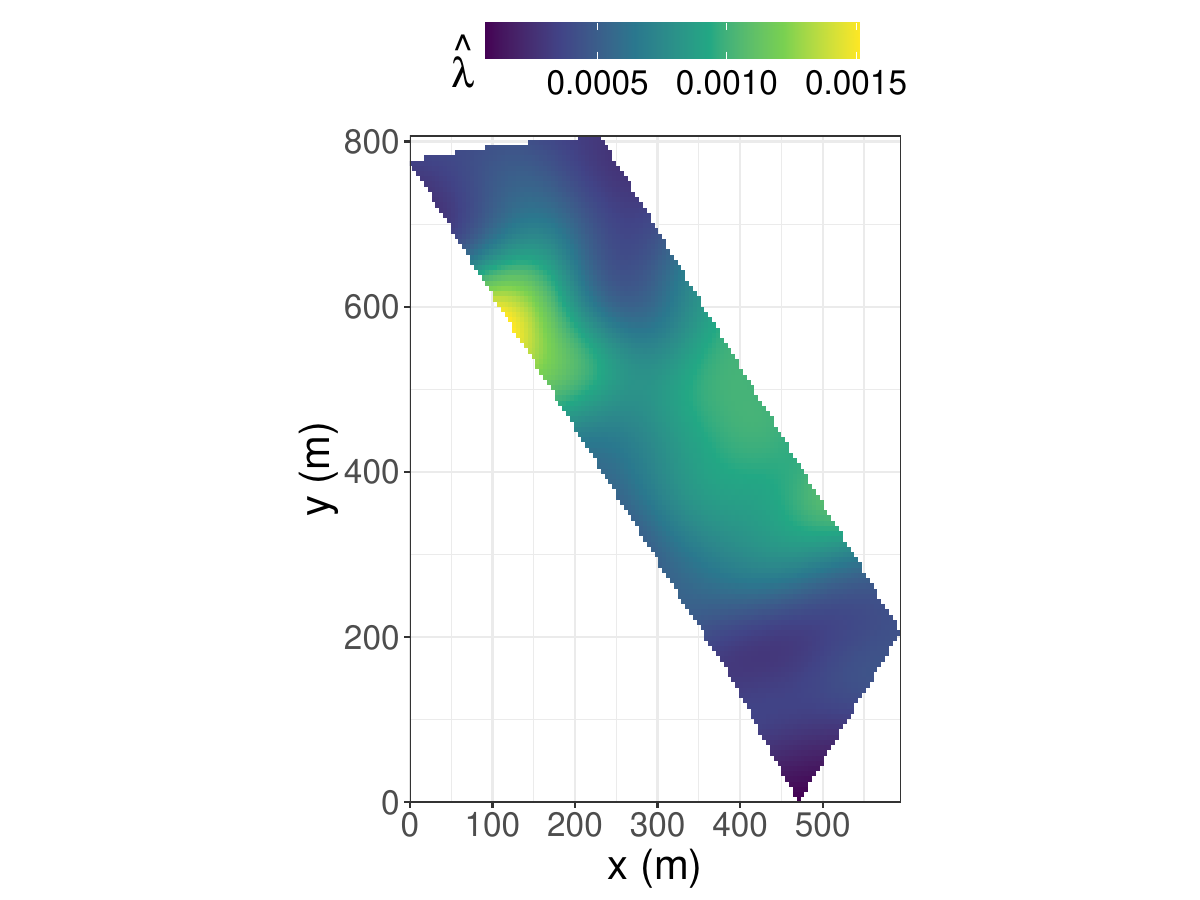}
        \caption{}
    \end{subfigure}
    \caption{(a) Observed point pattern for the artillery data (object and window to be verified) and (b) corresponding estimated first-order intensity.}
    \label{fig:realdata_2}

    \end{figure}

These data describe high-explosive impacts near Soledar in Eastern Ukraine, reporting 110 impacts over approximately $0.17\,km^2$ collected as \texttt{shelling2} in \texttt{spatstat.data}, with a polygonal observation window of approximately $0.17\,\mathrm{km}^2$. Coordinates are expressed in metres using an approximate planar projection based on the field centroid. The observed pattern and fitted intensity are shown in Figure \ref{fig:realdata_2}.
% TODO: Confirm shelling versus shelling2, the exact polygon, area and any subsequent projection or rescaling.

The estimation of an isotropic pair-correlation function on these data was considered by \cite{baddeley2025improved}, who explored the pcf behavior up to 100m. We explore the anisotropic pcf over displacements within a circle of radius $100\,\mathrm{m}$. 
\begin{figure}
    \centering
     \begin{subfigure}[b]{.45\textwidth}
        \includegraphics[width=.95\textwidth,trim={5cm 0 5cm 0},clip]{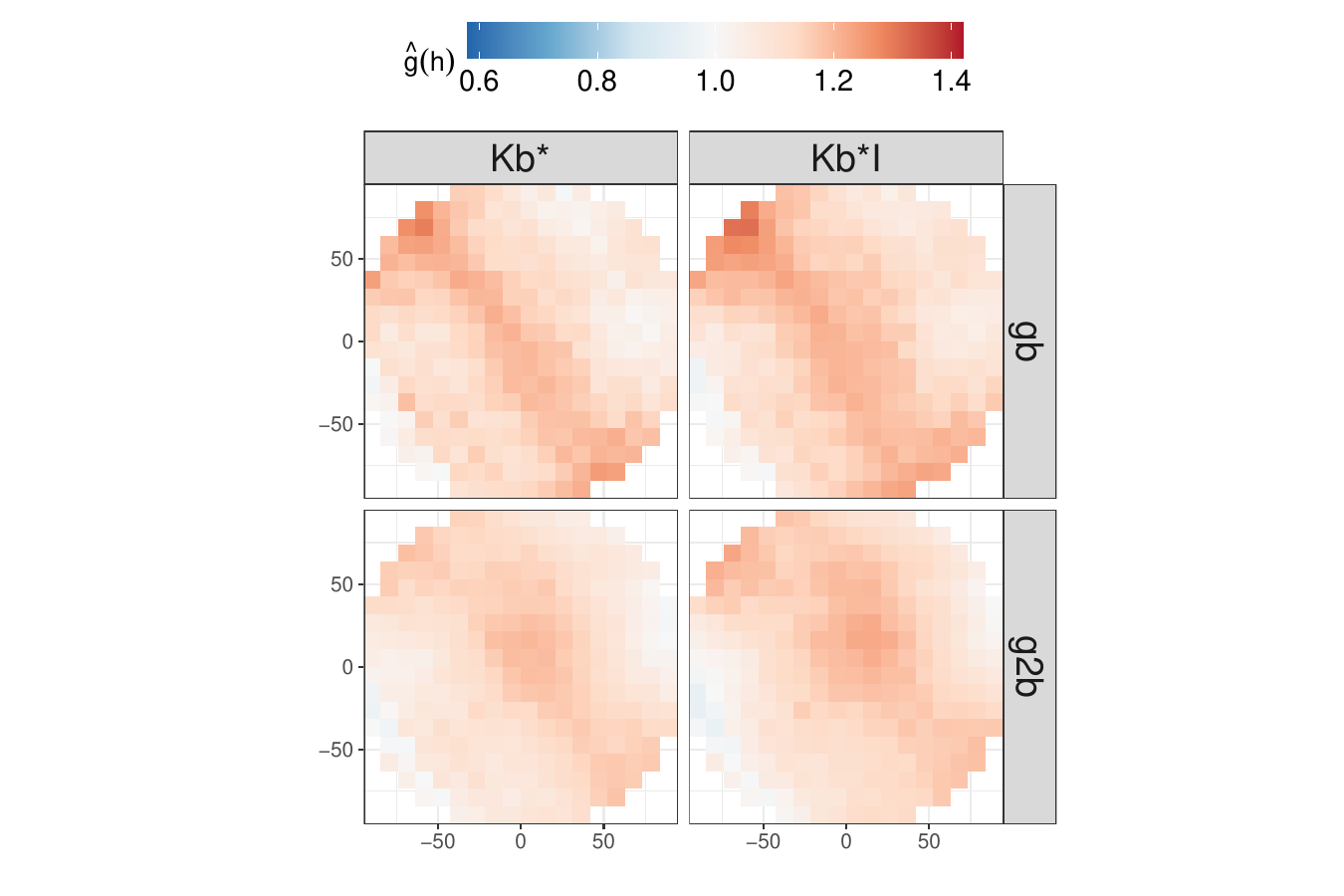}
        \caption{}
    \end{subfigure}
    \begin{subfigure}[b]{.45\textwidth}
        \includegraphics[width=.95\textwidth,trim={5cm 0 5cm 0},clip]{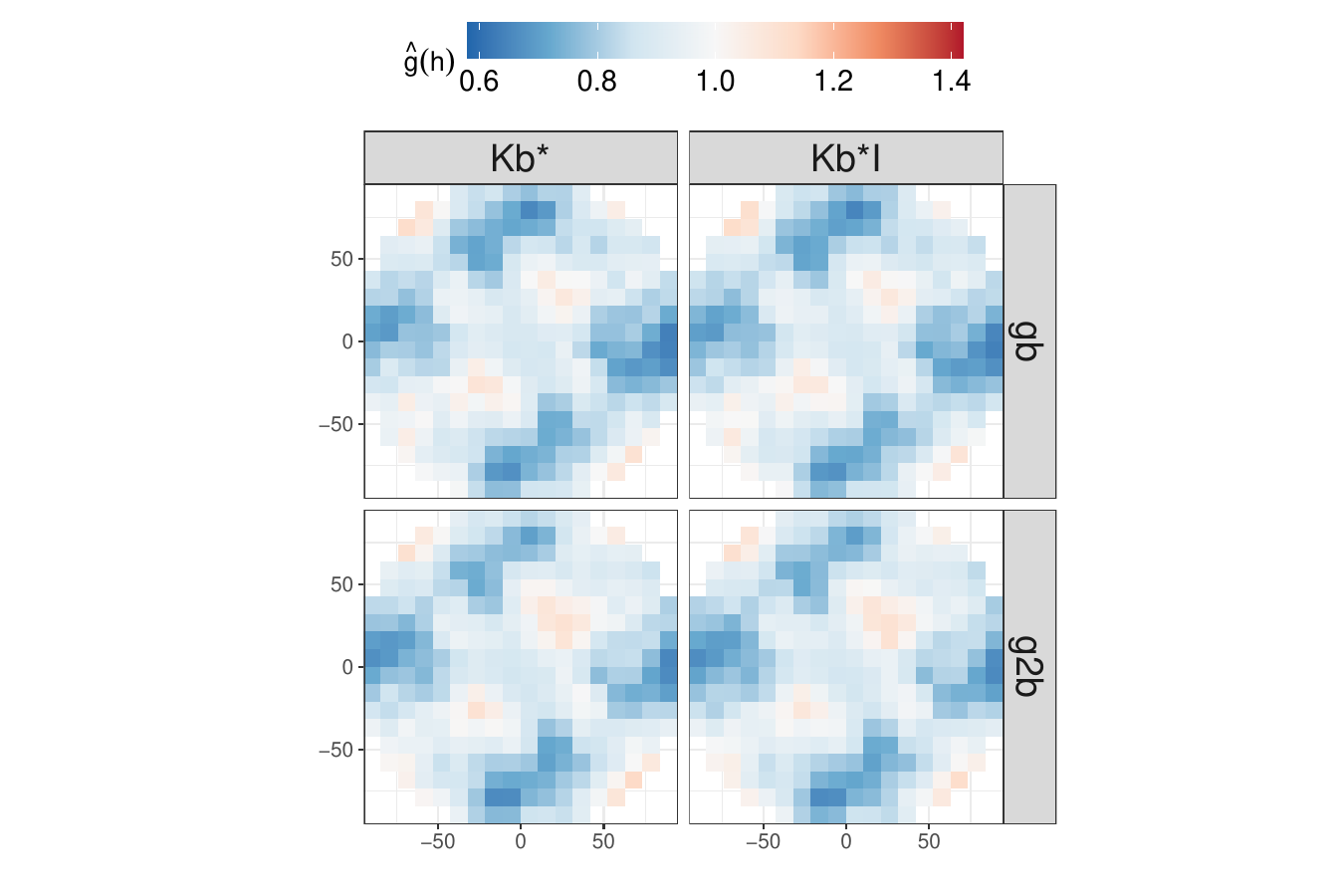}
        \caption{}
    \end{subfigure}
  \caption{Estimated pcf with (a) homogeneous and (b) inhomogeneous first-order intensity for the shelling data.}
   \label{fig:res_shelling}
\end{figure}
Under homogeneous first-order intensity, the estimates show a mild elevation above one over a broad range of displacements. The uncalibrated surfaces suggest a more persistent elevation along the northwest--southeast axis, while this directional contrast is less pronounced after calibration. The apparent range varies with direction and estimator, without a sharply defined cut-off.
After accounting for a non-homogeneous first-order intensity, the broad elevation is substantially reduced. A small central elevation remains in some panels, but values below one dominate much of the intermediate lag domain. These values are compatible with residual inhibition. However, as for the redwood data, their interpretation depends on the first-order smoothing specification. 

\section{Final Discussion}
\label{sec:discussion}

This paper develops a local-to-global framework for non-parametric estimation of the anisotropic pair correlation function of a spatial point process. The main idea is to use local estimates of intensity-reweighted reduced Palm intensities as building blocks for global estimation. While local pcf summaries have an established history, particularly in the isotropic LISA setting, our focus is their systematic construction and aggregation for a global anisotropic target, with the local kernel specification and pooling strategy chosen separately.

This representation explicitly factors edge correction in two separate but complementary steps. Window normalization or other standard edge correction strategies can be adopted to improve the boundary performance of every single local estimator, while further re-weighting strategies can be considered at the time of final aggregation into the global estimator. In particular, the customary translation-corrected estimator of the anisotropic PCF is recovered exactly through the specific combination of local non-correction and global re-weighting via internal border--intensity weights. Such an estimator is the main reference case within the framework. Furthermore, we develop an alternative theory of calibrated estimators, whose theory is developed only under the simplifying Poisson Process assumptions rather than general SOIRS.

We validate a non-exhaustive set of estimators within the proposed framework through an extensive simulation study. It includes both Poisson Process and Log-Gaussian Cox Process generation mechanisms and both known and estimated first-order intensity settings. 
The simulation study illustrates the practical value of this flexibility. The effect of a local kernel correction depends on the aggregation strategy and the generating process, while corrected border-weighted calibrated constructions perform well across the considered regimes. For instance, window kernel normalization of the local estimators consistently improves the calibrated estimators, but does not yield lower MISE on the marginal ones. Border correction, instead, is often effective in improving the empirical error, with few exceptions. On the contrary, inverse-intensity weighting, which recovers the customary estimator, is counter-productive across most of the scenarios. These results demonstrate the importance of choosing local correction and global aggregation jointly when designing an estimator.

The framework suggests several directions for further research. First, extending the variance and calibration theory to dependent processes would clarify which components of second-order structure are preserved by alternative constructions. Second, minimizing an approximate integrated mean squared error may provide a principled choice of aggregation weights, beyond the simple geometric and intensity-based choices examined here. 
A further extension concerns constrained isotropic estimation or conditional second-order structure that varies with the anchor location, yielding spatially varying measures of interaction. Finally, compactly supported kernels can be combined with spatial indexing, local-neighbor searches and parallel computation to make the framework practical for dense spatial and spatio-temporal patterns.

\bibliographystyle{abbrvnat}
\bibliography{biblio}

\clearpage
\newpage
\appendix

\section{Proofs}

\subsection{Proof of Proposition \ref{prop:localpcfestbias}}
\label{app:prooflocalpcfestbias}
Let $X$ be SOIRS under the assumptions of Proposition \ref{prop:localpcfestbias}. For a fixed anchor $\bs\in\calW$, the local sum is evaluated under the reduced Palm distribution. Campbell's formula gives
\begin{equation*}
\begin{aligned}
\bbE^{!\bs}\lsq\hat g_{\bs}(\bh)\rsq
&=\int_{\calW}\frac{k_b(\bu;\bs+\bh)}{\lambda(\bu)}\cdot \lambda^{!\bs}(\bu-\bs)\,d\bu=\int_{\calW}k_b(\bu;\bs+\bh)\cdot g(\bu-\bs)\,d\bu.
\end{aligned}
\end{equation*}
Expanding $g$ around $\bh$:
\begin{equation*}
g(\bu-\bs)=g(\bh)+(\bu-\bs-\bh)^\top\nabla g(\bh)
+\calO(\|\bu-\bs-\bh\|^2),
\end{equation*}
where the bounded Hessian condition controls the remainder on the contributing segments. Let's introduce the following quantities:
\begin{equation*}
\begin{aligned}
K_b(\calW;\bs+\bh)&:=\int_{\calW}k_b(\bu;\bs+\bh)\,d\bu,\\
\bolds{m}_1(\bs,\bh)&:=\int_{\calW}(\bu-\bs-\bh)k_b(\bu;\bs+\bh)\,d\bu,\\
m_2(\bs,\bh)&:=\int_{\calW}\|\bu-\bs-\bh\|^2 \cdot k_b(\bu;\bs+\bh)\,d\bu.
\end{aligned}
\end{equation*}
Substitution gives:
\begin{equation*}
\begin{aligned}
\bbE^{!\bs}\lsq\hat g_{\bs}(\bh)\rsq
&=g(\bh)\int_{\calW}k_b(\bu;\bs+\bh)\,d\bu+\nabla g(\bh)^\top\int_{\calW}(\bu-\bs-\bh)k_b(\bu;\bs+\bh)\,d\bu
+\calO(m_2(\bs,\bh))=\\
&=g(\bh)\cdot K_b(\calW;\bs+\bh)
+\nabla g(\bh)^\top\bolds{m}_1(\bs,\bh)+\calO(m_2(\bs,\bh)),
\end{aligned}
\end{equation*}
with the remainder $m_2\rightarrow0$ vanishing for a sufficiently narrow bandwidth $b\rightarrow 0$.\\
Subtracting $g(\bh)$ to $\bbE^{!\bs}\lsq\hat g_{\bs}(\bh)\rsq$ proves the bias formula.

\subsection{Proof of Proposition \ref{prop:localpcfestvar}}
\label{app:prooflocalpcfestvar}

For a non-homogeneous Poisson process, the reduced Palm process has the same distribution as $X$ by Slivnyak's theorem. Campbell's variance formula for a Poisson sum therefore gives
\begin{equation*}
\begin{aligned}
\bbV^{!\bs}\lsq\hat g_{\bs}(\bh)\rsq
&=\int_{\calW}\lrnd\frac{k_b(\bu;\bs+\bh)}{\lambda(\bu)}\rrnd^2
\lambda(\bu)\,d\bu=\int_{\calW}\frac{k_b(\bu;\bs+\bh)^2}{\lambda(\bu)}\,d\bu.
\end{aligned}
\end{equation*}
For a fixed square-integrable kernel, this is bounded by:
\begin{equation*}
\frac{1}{\inf_{\calW}\lambda}\cdot \int_{\calW}k_b(\bu;\bs+\bh)^2\,d\bu,
\end{equation*}
which tends to zero as $\inf_{\calW}\lambda\rightarrow\infty$. This proves the proposition.

\subsection{Proof of Proposition \ref{prop:globalpcfestbias}}
\label{app:proofglobalpcfestbias}
Under the same assumptions of Proposition \ref{prop:localpcfestbias}, recall that the bias of the local estimator is defined as $\calB_{g}\lrnd\hat{g}_{\bs}(\bh)\rrnd=\bbE^{!\bs}\lsq\hat{g}_{\bs}(\bh)\rsq-g(\bh)$.
Now, consider the expectation of the global estimator $\hat{g}(\bh)$ given in Equation \eqref{eq:globalpcfest}:
\begin{equation*}
    \bbE\lsq\hat{g}(\bh)\rsq=\frac{1}{\Lambda(\calW)}\cdot\bbE\lsq\sum_{\bs\in X}\hat{g}_{\bs}(\bh)\rsq
\end{equation*}
Applying the Campbell-Mecke formula we get:
\begin{equation*}
    \begin{aligned}
        \bbE\lsq\hat{g}(\bh)\rsq&=\frac{1}{\Lambda(\calW)}\cdot\int_\calW\lambda(\bs)\cdot \bbE^{!\bs}\lsq\hat{g}_{\bs}(\bh)\rsq\,d\bs=\frac{1}{\Lambda(\calW)}\cdot\int_\calW\lambda(\bs)\cdot \lrnd g(\bh)+\calB_{g}\lrnd\hat{g}_{\bs}(\bh)\rrnd\rrnd\,d\bs=\\
        &=g(\bh)+\frac{1}{\Lambda(\calW)}\cdot \int_\calW \calB_{g}\lrnd\hat{g}_{\bs}(\bh)\rrnd\cdot \lambda(\bs)\,d\bs.
    \end{aligned}
\end{equation*}
Hence:
\begin{equation*}
\begin{aligned}
    \calB_{g}\lrnd\hat{g}(\bh)\rrnd&:=\bbE\lsq\hat{g}(\bh)\rsq-g(\bh)=\frac{1}{\Lambda(\calW)}\cdot \int_\calW \calB_{g}\lrnd\hat{g}_{\bs}(\bh)\rrnd\cdot \lambda(\bs)\,d\bs
\end{aligned}
\end{equation*}

\subsection{Proof of Proposition \ref{prop:globalpcfestvar}}
\label{app:proofglobalpcfestvar}

Let $X$ be a non-homogeneous Poisson process with positive intensity on $\calW$, under the integrability assumptions of Proposition \ref{prop:globalpcfestvar}. Define:
\begin{equation*}
S_{\bh}:=\sum_{\bs\in X}\sum_{\bu\in X\setminus\{\bs\}}
\frac{k_b(\bu;\bs+\bh)}{\lambda(\bu)}.
\end{equation*}
Then $\hat g(\bh)=S_{\bh}/\Lambda(\calW)$ and
\begin{equation*}
\bbV\lsq\hat g(\bh)\rsq
=\frac{\bbE(S_{\bh}^2)-\bbE(S_{\bh})^2}{\Lambda(\calW)^2}.
\end{equation*}
By Campbell--Mecke we have that:
\begin{equation*}
\bbE(S_{\bh})=\int_{\calW}\int_{\calW}
\frac{k_b(\bu;\bs+\bh)}{\lambda(\bu)}\,\Lambda(d\bu)\,\Lambda(d\bs).
\end{equation*}
We leave this term in integral form because its square cancels with part of the second moment. Expanding $S_{\bh}^2$ gives products of two ordered pairs, $(\bs,\bu)$ and $(\bv,\bnu)$. As in the original derivation, we distinguish three types of contributions; all indices described as distinct below are mutually distinct.
\begin{itemize}
\item[(I)] All four points are distinct. Their expected contribution is
\begin{equation*}
\begin{aligned}
(I)&=\iiiint_{\calW^4}
\frac{k_b(\bu;\bs+\bh)}{\lambda(\bu)}\cdot\frac{k_b(\bnu;\bv+\bh)}{\lambda(\bnu)}
\,\Lambda(d\bnu)\,\Lambda(d\bv)\,\Lambda(d\bu)\,\Lambda(d\bs)\\
&=\lrnd\iint_{\calW^2}\frac{k_b(\bu;\bs+\bh)}{\lambda(\bu)}
\,\Lambda(d\bu)\,\Lambda(d\bs)\rrnd^2=\bbE(S_{\bh})^2.
\end{aligned}
\end{equation*}
The diagonals have zero measure for the diffuse intensity, so this cancels exactly in the variance.

\item[(II)] The two ordered pairs share exactly one point, say $\bs$. It may act as an anchor in both, a neighbor in both, or an anchor in one and a neighbor in the other. The four possibilities factor as:
\begin{equation*}
\left\{\frac{k_b(\bu;\bs+\bh)}{\lambda(\bu)}
+\frac{k_b(\bs;\bu+\bh)}{\lambda(\bs)}\right\}
\left\{\frac{k_b(\bv;\bs+\bh)}{\lambda(\bv)}
+\frac{k_b(\bs;\bv+\bh)}{\lambda(\bs)}\right\}.
\end{equation*}
Integrating over the three mutually distinct points gives:
\begin{equation*}
\begin{aligned}
(II)&=\int_{\calW}\left[\int_{\calW}
\lrnd \frac{k_b(\bu;\bs+\bh)}{\lambda(\bu)}
+\frac{k_b(\bs;\bu+\bh)}{\lambda(\bs)}\rrnd\Lambda(d\bu)\right]^2\Lambda(d\bs)=\\
&=\int_{\calW}\lrnd K_b(\calW;\bs+\bh)
+\frac{1}{\lambda(\bs)}\cdot\int_{\calW}k_b(\bs;\bu+\bh)\lambda(\bu)\,d\bu\rrnd^2\cdot\lambda(\bs)\,d\bs=\\
&=\int_{\calW}K_b(\calW;\bs+\bh)^2\cdot\lambda(\bs)\,d\bs+\int_{\calW}\frac{1}{\lambda(\bs)}\cdot \lrnd\int_{\calW}k_b(\bs;\bu+\bh)\lambda(\bu)\,d\bu\rrnd^2\,d\bs+\\
&\qquad+2\cdot\int_{\calW}K_b(\calW;\bs+\bh)\cdot \int_{\calW}k_b(\bs;\bu+\bh)\lambda(\bu)\,d\bu\,d\bs.
\end{aligned}
\end{equation*}
The local window mass must remain in both the first term and the mixed term. It can be replaced by one only under the corresponding normalization condition.

\item[(III)] Both points are shared. The pairs are identical or reciprocal, giving
\begin{equation*}
\begin{aligned}
(III)&=\iint_{\calW^2}\left[\lrnd \frac{k_b(\bu;\bs+\bh)}{\lambda(\bu)}\rrnd^2
+\frac{k_b(\bu;\bs+\bh)}{\lambda(\bu)}\cdot\frac{k_b(\bs;\bu+\bh)}{\lambda(\bs)}\right]\Lambda(d\bu)\Lambda(d\bs)=\\
&=\int_{\calW}\lambda(\bs)\int_{\calW}
\frac{k_b(\bu;\bs+\bh)^2}{\lambda(\bu)}\,d\bu\,d\bs+\int_{\calW}\int_{\calW}
k_b(\bu;\bs+\bh)\cdot k_b(\bs;\bu+\bh)\,d\bu\,d\bs.
\end{aligned}
\end{equation*}
The first term aggregates the local Poisson variance; the second accounts for reciprocal pairs.
\end{itemize}
Therefore $\bbV(S_{\bh})=(II)+(III)$, and division by $\Lambda(\calW)^2$ gives the final result.

For the infill result, let $K_M(\bh)=\sup_{\bu,\bs\in\calW}k_b(\bu;\bs+\bh)<\infty$ and $R_\lambda=\int_{\calW}1/\lambda(\bs)\,d\bs$. Bounding each of the same five terms gives:
\begin{equation*}
\begin{aligned}
\bbV\lsq\hat g(\bh)\rsq
&\leq\frac{K_M(\bh)^2}{\Lambda(\calW)^2}\cdot
\lrnd |\calW|^2\cdot\Lambda(\calW)+\Lambda(\calW)^2\cdot R_\lambda
+2\cdot |\calW|^2\cdot \Lambda(\calW)+\Lambda(\calW)\cdot R_\lambda+|\calW|^2\rrnd =\\
&=K_M(\bh)^2\lrnd \frac{3\cdot |\calW|^2}{\Lambda(\calW)}
+R_\lambda+\frac{R_\lambda}{\Lambda(\calW)}+\frac{|\calW|^2}{\Lambda(\calW)^2}\rrnd.
\end{aligned}
\end{equation*}
Here the first bound uses $K_b(\calW;\bs+\bh)^2\leq K_M(\bh)^2 |\calW|^2$, including both squares. On a fixed finite window, $\inf_{\calW}\lambda\rightarrow\infty$ implies $R_\lambda\rightarrow0$ and $\Lambda(\calW)\rightarrow\infty$. The bound tends to zero, proving the second statement.

\subsection{Proof of Lemma \ref{prop:internalreweight}}
\label{app:internalreweight}

For a fixed anchor $\bs\in\calW$, define the internally weighted
local contribution
\[
    \hat g_{\bs}^I(\bh):=\sum_{\bx_j\in X\setminus\{\bs\}}
      w^*(\bs,\bx_j-\bs)\cdot \frac{k_b(\bx_j;\bs+\bh)}{\lambda(\bx_j)}.
\]
Under the reduced Palm distribution at $\bs$, Campbell's formula
and the SOIRS identity give
\[
\begin{aligned}
    \bbE^{!\bs}\{\hat g_{\bs}^I(\bh)\}
    &=\int_{\calW}
      w^*(\bs,\bu-\bs)\cdot 
      \frac{k_b(\bu;\bs+\bh)}{\lambda(\bu)}\cdot
      \lambda^{!\bs}(\bu-\bs)\,d\bu=\\
    &=\int_{\calW}
      k_b(\bu;\bs+\bh)\cdot
      w^*(\bs,\bu-\bs)\cdot g(\bu-\bs)\,d\bu.
\end{aligned}
\]
Write $g^I(\bs,\bv):=w^*(\bs,\bv)g(\bv)$. Expanding this weighted target around $\bh$, with $\bs$ fixed, yields:
\[
\begin{aligned}
    g^I(\bs,\bu-\bs)
    =&w^*(\bs,\bh)\cdot g(\bh)+\lrnd w^*(\bs,\bh)\cdot\nabla g(\bh)
          +g(\bh)\cdot\nabla_{\bh}w^*(\bs,\bh)\rrnd^{\top}(\bu-\bs-\bh)+\\
       &+\calO\bigl(\|\bu-\bs-\bh\|^2\bigr),
\end{aligned}
\]
where the remainder bound is uniform across contributing anchors
under the assumptions of the lemma.
Multiplying by the kernel and integrating over $\calW$, we obtain
\[
\begin{aligned}
    \bbE^{!\bs}\{\hat g_{\bs}^I(\bh)\}=&w^*(\bs,\bh)\cdot g(\bh)\cdot K_b(\calW;\bs+\bh)+\\
       &+\lrnd w^*(\bs,\bh)\cdot\nabla g(\bh)+g(\bh)\cdot \nabla_{\bh}w^*(\bs,\bh)\rrnd^{\top}\cdot\bolds{m}_1(\bs,\bh)\\
       &+\calO\bigl(m_2(\bs,\bh)\bigr).
\end{aligned}
\]
Subtracting from the original re-weighted estimator:
\[
\begin{aligned}
    \bbE\{\hat g_w^I(\bh)\}-\bbE\{\hat g_w(\bh)\}
    =\int_{\calW}\lambda(\bs)\cdot
      \left[
        \bbE^{!\bs}\{\hat g_{\bs}^I(\bh)\}
        -w^*(\bs,\bh)\cdot\bbE^{!\bs}\{\hat g_{\bs}(\bh)\}
      \right]d\bs,
\end{aligned}
\]
and substitution, together with the uniform remainder bound, yields
\[
\begin{aligned}
    \bbE\{\hat g_w^I(\bh)\}-\bbE\{\hat g_w(\bh)\}
    =&g(\bh)\cdot\int_{\calW}
        \nabla_{\bh}w^*(\bs,\bh)^{\top}
        \bolds{m}_1(\bs,\bh)\cdot\lambda(\bs)\,d\bs\\
       &+\calO\left(
         \int_{\calW}m_2(\bs,\bh)\lambda(\bs)\,d\bs
         \right),
\end{aligned}
\]
which proves the stated expansion.

\subsection{Proof of Proposition \ref{prop:localpcfest_condbias}}
\label{app:prooflocalpcfest_condbias}
Condition on a labeled anchor $\bX_i=\bx_i$ and the original Poisson count $N=n$. The $n-1$ remaining locations are iid with density $f(\bu)=\lambda(\bu)/\Lambda(\calW)$. Their displacement density is $f_c(\bu-\bx_i\given\bx_i)=f(\bu)$, with the displacement $\bu-\bx_i$ in that order. Hence
\begin{equation*}
\begin{aligned}
\bbE^{!\bx_i}\lsq\hat g_{\bx_i}(\bh)\given N=n\rsq
&=\sum_{j\neq i}\int_{\calW}
\frac{k_b(\bu;\bx_i+\bh)}{\lambda(\bu)}f(\bu)\,d\bu=\frac{n-1}{\Lambda(\calW)}\cdot\int_{\calW}k_b(\bu;\bx_i+\bh)\,d\bu\\
&=\frac{n-1}{\Lambda(\calW)}\cdot\bbE^{!\bx_i}\lsq\hat g_{\bx_i}(\bh)\rsq.
\end{aligned}
\end{equation*}
The last equality uses the unconditional Poisson Palm expectation, which is the kernel window mass. This proves the proposition.

\subsection{Proof of Proposition \ref{prop:globalpcfest_condexp}}
\label{app:proofglobalpcfest_condexp}
Under conditional Poisson sampling, every anchor has density $f(\bs)=\lambda(\bs)/\Lambda(\calW)$. By Proposition \ref{prop:localpcfest_condbias},
\begin{equation*}
\begin{aligned}
\bbE\lsq\hat g(\bh)\given N=n\rsq&=\frac{n}{\Lambda(\calW)}\int_{\calW}
\bbE^{!\bs}\lsq\hat g_{\bs}(\bh)\given N=n\rsq f(\bs)\,d\bs=\\
&=\frac{n(n-1)}{\Lambda(\calW)^3}\cdot
\int_{\calW}\bbE^{!\bs}\lsq\hat g_{\bs}(\bh)\rsq\lambda(\bs)\,d\bs=\frac{n(n-1)}{\Lambda(\calW)^2}\cdot\bbE\lsq\hat g(\bh)\rsq.
\end{aligned}
\end{equation*}
This proves the statement.

\section{Details of the simulation scheme}

\subsection{Non-Homogeneous Poisson Process}
\begin{figure}
    \centering
    \includegraphics[width=0.5\linewidth]{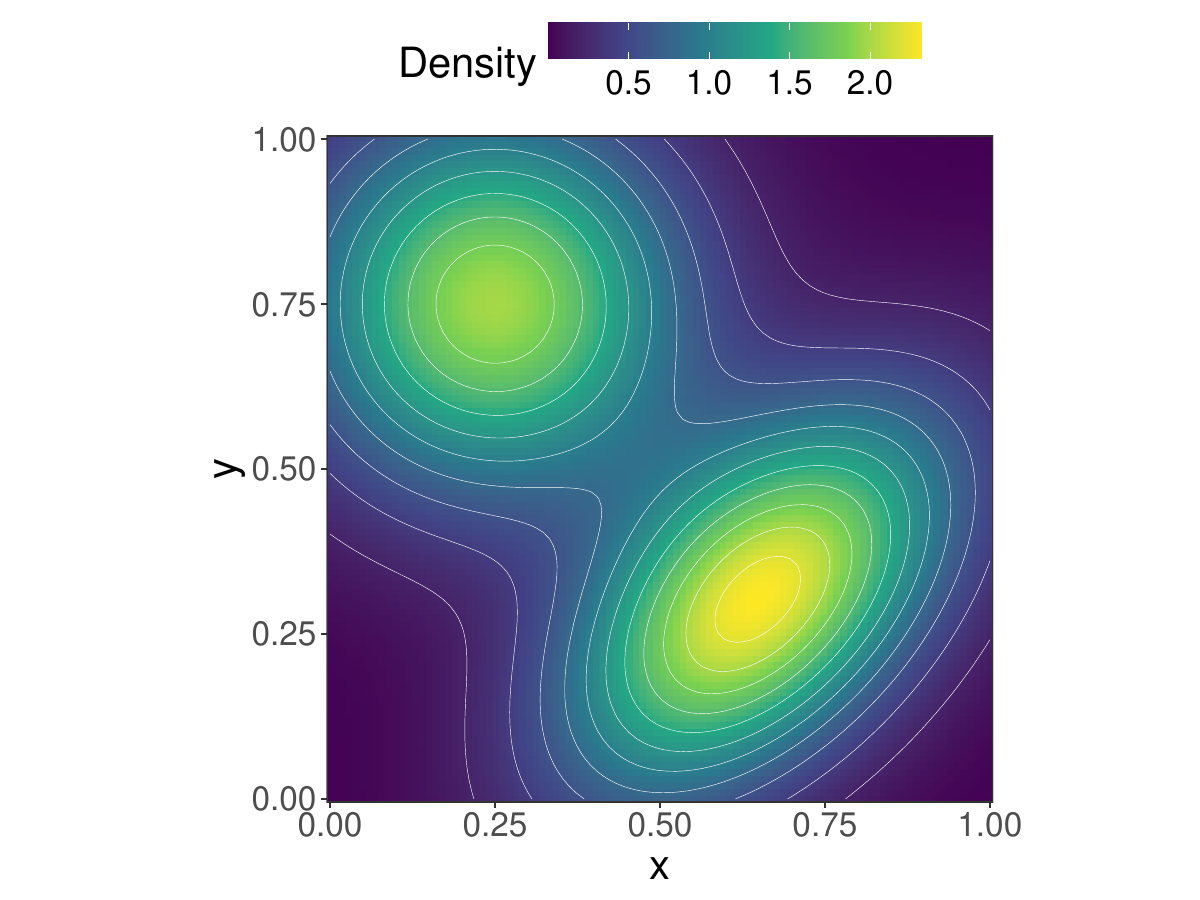}
    \caption{True density underlying the NHPP scenario.}
    \label{fig:app_truenhpp}
\end{figure}

Under the NHPP setting, data are generated by assuming a true intensity that results from a two-component bivariate gaussian mixture with mean parameter vectors $\bmu_1 = (0.65, 0.30)^T$ and $\bmu_2 = (0.25, 0.75)^T$ and variance-covariance matrices
\begin{equation*}
    \bSigma_1 = \begin{bmatrix}
        0.04 \quad 0.02 \\
        0.02 \quad 0.04
    \end{bmatrix} \qquad \text{ and } \qquad \bSigma_2 = \begin{bmatrix}
        0.04 \quad 0.00 \\
        0.00 \quad 2.00
    \end{bmatrix},
\end{equation*}
for the first and second component, respectively. The mixture weights are both fixed equal to 0.5. The true underlying density of the NHPP is reported in Figure \ref{fig:app_truenhpp}.

\subsection{Log-Gaussian Cox Process}
Under the LGCP setting, data are generated for both the isotropic and anisotropic case. Precisely, conditional on a latent Gaussian random field $Z(\mathbf{s})$, the point process is assumed to be Poisson with intensity
\[
\Lambda(\mathbf{s})=\exp\{Z(\mathbf{s})\},
\qquad
Z(\mathbf{s})=\mu+Y(\mathbf{s}),
\]
where $Y(\mathbf{s})$ is a zero-mean stationary Gaussian random field with variance $\sigma^2$ and Matérn covariance function 
\begin{equation*}
    C(\mathbf{h})=\sigma^2\cdot\frac{2^{1-\nu}}{\Gamma(\nu)}\cdot\left(\sqrt{2\nu}\cdot\frac{\|\mathbf{h}\|}{\rho}\right)^\nu\cdot K_\nu\left(\sqrt{2\nu}\cdot\frac{\|\mathbf{h}\|}{\rho}\right),
\end{equation*}
where $K_\nu(\cdot)$ denotes the modified Bessel function of the second kind.

The mean parameter is set to
\[
\mu=\log(100)-\frac{\sigma^2}{2},
\]
so that the marginal intensity satisfies
\[
\mathbb{E}\lsq\Lambda(\mathbf{s})\rsq
=\exp\left(\mu+\frac{\sigma^2}{2}\right)=100.
\]
For the isotropic LGCP, the covariance parameters are fixed at $\sigma^2=0.5$, $\rho=0.2$, and $\nu=5$.%, with anisotropy parameters $\delta=1$ and $\theta=0$.

For the anisotropic LGCP, the same variance and smoothness parameters are retained, while the correlation range is set to $\rho=0.3$. Anisotropy is introduced through an area-preserving linear transformation of the spatial coordinates. Let
\[
R(\theta)=
\begin{pmatrix}
\cos\theta & -\sin\theta\\
\sin\theta & \cos\theta
\end{pmatrix},
\]
and define
\[
A_{\mathrm{rot}}
=
R(\theta)
\begin{pmatrix}
\sqrt{\delta} & 0\\
0 & 1/\sqrt{\delta}
\end{pmatrix}
R(\theta)^\top.
\]
Since $\det(A_{\mathrm{rot}})=1$, this transformation preserves the area of the observation domain. The anisotropic distance is then defined as
\[
d_A(\mathbf{h})=
\left\|A_{\mathrm{rot}}^{-1}\mathbf{h}\right\|,
\]
and the covariance function is obtained by replacing the Euclidean distance in the Matérn covariance with this anisotropic distance,
\begin{equation*}
    C_A(\mathbf{h})=\sigma^2\cdot\frac{2^{1-\nu}}{\Gamma(\nu)}\cdot\left(\sqrt{2\nu}\cdot\frac{d_A(\mathbf{h})}{\rho}\right)^\nu\cdot K_\nu\left(\sqrt{2\nu}\cdot\frac{d_A(\mathbf{h})}{\rho}\right).
\end{equation*}
Specifically, the anisotropy ratio is fixed at $\delta=0.2$ and the principal direction at $\theta=\pi/4$.

\end{document}